\documentclass[conference]{IEEEtran}
\usepackage[T1]{fontenc}
\usepackage{amsmath,amssymb,amsthm,booktabs,graphicx,url,microtype}
\usepackage[hidelinks]{hyperref}
\newtheorem{theorem}{Theorem}\newtheorem{proposition}{Proposition}
\def\N#1{\ifcsname N:#1\endcsname\csname N:#1\endcsname\else\errmessage{missing #1}\fi}
\def\I#1{\ifcsname I:#1\endcsname\csname I:#1\endcsname\else\errmessage{missing #1}\fi}
\def\X#1{\ifcsname X:#1\endcsname\csname X:#1\endcsname\else\errmessage{missing #1}\fi}
\def\Y#1{\ifcsname Y:#1\endcsname\csname Y:#1\endcsname\else\errmessage{missing #1}\fi}
\expandafter\def\csname N:p17/het50/a0.001_k10_cal-margin0.5/access gap10\endcsname{13.6}%
\expandafter\def\csname I:p17/het50/a0.001_k10_cal-margin0.5/access gap10\endcsname{[10.7, 16.8]}%
\expandafter\def\csname Y:p17/het50/a0.001_k10_cal-margin0.5/access gap10\endcsname{7.5}%
\expandafter\def\csname X:p17/het50/a0.001_k10_cal-margin0.5/access gap10\endcsname{19.1}%
\expandafter\def\csname N:p17/het50/a0.001_k10_cal-padonly/access gap10\endcsname{12.3}%
\expandafter\def\csname I:p17/het50/a0.001_k10_cal-padonly/access gap10\endcsname{[9.3, 15.3]}%
\expandafter\def\csname Y:p17/het50/a0.001_k10_cal-padonly/access gap10\endcsname{9.3}%
\expandafter\def\csname X:p17/het50/a0.001_k10_cal-padonly/access gap10\endcsname{18.0}%
\expandafter\def\csname N:p17/het50/a0.001_k10_cal-two/access gap10\endcsname{17.2}%
\expandafter\def\csname I:p17/het50/a0.001_k10_cal-two/access gap10\endcsname{[11.9, 22.6]}%
\expandafter\def\csname Y:p17/het50/a0.001_k10_cal-two/access gap10\endcsname{10.7}%
\expandafter\def\csname X:p17/het50/a0.001_k10_cal-two/access gap10\endcsname{23.5}%
\expandafter\def\csname N:p17/het50/access full\endcsname{24.0}%
\expandafter\def\csname I:p17/het50/access full\endcsname{[13.3, 35.6]}%
\expandafter\def\csname Y:p17/het50/access full\endcsname{19.3}%
\expandafter\def\csname X:p17/het50/access full\endcsname{38.0}%
\expandafter\def\csname N:p17/het50/class Botnet full\endcsname{55.9}%
\expandafter\def\csname I:p17/het50/class Botnet full\endcsname{[29.4, 82.7]}%
\expandafter\def\csname Y:p17/het50/class Botnet full\endcsname{42.0}%
\expandafter\def\csname X:p17/het50/class Botnet full\endcsname{98.0}%
\expandafter\def\csname N:p17/het50/access one\endcsname{25.5}%
\expandafter\def\csname I:p17/het50/access one\endcsname{[16.1, 35.7]}%
\expandafter\def\csname Y:p17/het50/access one\endcsname{21.7}%
\expandafter\def\csname X:p17/het50/access one\endcsname{34.2}%
\expandafter\def\csname N:p17/het50/access secrecy\endcsname{1.2}%
\expandafter\def\csname I:p17/het50/access secrecy\endcsname{[0.9, 1.6]}%
\expandafter\def\csname Y:p17/het50/access secrecy\endcsname{0.7}%
\expandafter\def\csname X:p17/het50/access secrecy\endcsname{2.2}%
\expandafter\def\csname N:p17/het50/access share\endcsname{26.1}%
\expandafter\def\csname I:p17/het50/access share\endcsname{[16.8, 36.6]}%
\expandafter\def\csname Y:p17/het50/access share\endcsname{22.8}%
\expandafter\def\csname X:p17/het50/access share\endcsname{34.7}%
\expandafter\def\csname N:p17/het50/class SSH-Patator clean10\endcsname{16.0}%
\expandafter\def\csname I:p17/het50/class SSH-Patator clean10\endcsname{[0.0, 37.0]}%
\expandafter\def\csname Y:p17/het50/class SSH-Patator clean10\endcsname{16.0}%
\expandafter\def\csname X:p17/het50/class SSH-Patator clean10\endcsname{16.0}%
\expandafter\def\csname N:p17/het50/access fresh10\endcsname{44.0}%
\expandafter\def\csname I:p17/het50/access fresh10\endcsname{[37.9, 51.1]}%
\expandafter\def\csname Y:p17/het50/access fresh10\endcsname{36.1}%
\expandafter\def\csname X:p17/het50/access fresh10\endcsname{52.1}%
\expandafter\def\csname N:p17/het50/class Botnet fresh10\endcsname{87.8}%
\expandafter\def\csname I:p17/het50/class Botnet fresh10\endcsname{[76.8, 96.6]}%
\expandafter\def\csname Y:p17/het50/class Botnet fresh10\endcsname{75.2}%
\expandafter\def\csname X:p17/het50/class Botnet fresh10\endcsname{100.0}%
\expandafter\def\csname N:p17/het50/class SSH-Patator fresh10\endcsname{40.7}%
\expandafter\def\csname I:p17/het50/class SSH-Patator fresh10\endcsname{[25.4, 57.8]}%
\expandafter\def\csname Y:p17/het50/class SSH-Patator fresh10\endcsname{24.5}%
\expandafter\def\csname X:p17/het50/class SSH-Patator fresh10\endcsname{56.5}%
\expandafter\def\csname N:p17/het50/access static10\endcsname{26.1}%
\expandafter\def\csname I:p17/het50/access static10\endcsname{[16.8, 36.6]}%
\expandafter\def\csname Y:p17/het50/access static10\endcsname{22.8}%
\expandafter\def\csname X:p17/het50/access static10\endcsname{34.7}%
\expandafter\def\csname N:p17/het50/class Botnet static10\endcsname{58.7}%
\expandafter\def\csname I:p17/het50/class Botnet static10\endcsname{[35.9, 81.5]}%
\expandafter\def\csname Y:p17/het50/class Botnet static10\endcsname{49.9}%
\expandafter\def\csname X:p17/het50/class Botnet static10\endcsname{84.3}%
\expandafter\def\csname N:p17/het50/class SSH-Patator static10\endcsname{19.3}%
\expandafter\def\csname I:p17/het50/class SSH-Patator static10\endcsname{[3.5, 39.9]}%
\expandafter\def\csname Y:p17/het50/class SSH-Patator static10\endcsname{17.0}%
\expandafter\def\csname X:p17/het50/class SSH-Patator static10\endcsname{21.8}%
\expandafter\def\csname N:p17/het50/class Botnet camp n1000 r200 fresh\endcsname{42.2}%
\expandafter\def\csname I:p17/het50/class Botnet camp n1000 r200 fresh\endcsname{[17.9, 68.5]}%
\expandafter\def\csname Y:p17/het50/class Botnet camp n1000 r200 fresh\endcsname{25.5}%
\expandafter\def\csname X:p17/het50/class Botnet camp n1000 r200 fresh\endcsname{58.0}%
\expandafter\def\csname N:p17/het50/class FTP-Patator camp n1000 r200 fresh\endcsname{0.0}%
\expandafter\def\csname I:p17/het50/class FTP-Patator camp n1000 r200 fresh\endcsname{[0.0, 0.0]}%
\expandafter\def\csname Y:p17/het50/class FTP-Patator camp n1000 r200 fresh\endcsname{0.0}%
\expandafter\def\csname X:p17/het50/class FTP-Patator camp n1000 r200 fresh\endcsname{0.0}%
\expandafter\def\csname N:p17/het50/class SSH-Patator camp n1000 r200 fresh\endcsname{16.0}%
\expandafter\def\csname I:p17/het50/class SSH-Patator camp n1000 r200 fresh\endcsname{[0.0, 37.0]}%
\expandafter\def\csname Y:p17/het50/class SSH-Patator camp n1000 r200 fresh\endcsname{16.0}%
\expandafter\def\csname X:p17/het50/class SSH-Patator camp n1000 r200 fresh\endcsname{16.0}%
\expandafter\def\csname N:p17/het50/access camp n1000 r200 static-fresh\endcsname{6.7}%
\expandafter\def\csname I:p17/het50/access camp n1000 r200 static-fresh\endcsname{[4.3, 9.0]}%
\expandafter\def\csname Y:p17/het50/access camp n1000 r200 static-fresh\endcsname{3.1}%
\expandafter\def\csname X:p17/het50/access camp n1000 r200 static-fresh\endcsname{10.1}%
\expandafter\def\csname N:p17/het50/access B1 fresh10\endcsname{32.0}%
\expandafter\def\csname I:p17/het50/access B1 fresh10\endcsname{[28.0, 36.4]}%
\expandafter\def\csname Y:p17/het50/access B1 fresh10\endcsname{21.6}%
\expandafter\def\csname X:p17/het50/access B1 fresh10\endcsname{41.8}%
\expandafter\def\csname N:p17/het50/access sur one\endcsname{6.8}%
\expandafter\def\csname I:p17/het50/access sur one\endcsname{[6.1, 7.5]}%
\expandafter\def\csname Y:p17/het50/access sur one\endcsname{5.2}%
\expandafter\def\csname X:p17/het50/access sur one\endcsname{8.8}%
\expandafter\def\csname N:p17/het50/access sur fresh10\endcsname{22.9}%
\expandafter\def\csname I:p17/het50/access sur fresh10\endcsname{[19.4, 26.8]}%
\expandafter\def\csname Y:p17/het50/access sur fresh10\endcsname{13.9}%
\expandafter\def\csname X:p17/het50/access sur fresh10\endcsname{37.1}%
\expandafter\def\csname N:p17/het50/access sur static10\endcsname{10.7}%
\expandafter\def\csname I:p17/het50/access sur static10\endcsname{[8.7, 13.5]}%
\expandafter\def\csname Y:p17/het50/access sur static10\endcsname{7.4}%
\expandafter\def\csname X:p17/het50/access sur static10\endcsname{22.6}%
\expandafter\def\csname N:p17/het50/fpr\endcsname{0.5}%
\expandafter\def\csname I:p17/het50/fpr\endcsname{[nan, nan]}%
\expandafter\def\csname Y:p17/het50/fpr\endcsname{0.4}%
\expandafter\def\csname X:p17/het50/fpr\endcsname{0.5}%
\expandafter\def\csname N:p17/het50/fpr_full\endcsname{0.5}%
\expandafter\def\csname I:p17/het50/fpr_full\endcsname{[nan, nan]}%
\expandafter\def\csname Y:p17/het50/fpr_full\endcsname{0.4}%
\expandafter\def\csname X:p17/het50/fpr_full\endcsname{0.5}%
\expandafter\def\csname N:p17/het50/bad\endcsname{17.9}%
\expandafter\def\csname I:p17/het50/bad\endcsname{[nan, nan]}%
\expandafter\def\csname Y:p17/het50/bad\endcsname{5.5}%
\expandafter\def\csname X:p17/het50/bad\endcsname{56.9}%
\expandafter\def\csname N:p17/het50/day0\endcsname{0.6}%
\expandafter\def\csname I:p17/het50/day0\endcsname{[nan, nan]}%
\expandafter\def\csname Y:p17/het50/day0\endcsname{0.6}%
\expandafter\def\csname X:p17/het50/day0\endcsname{0.8}%
\expandafter\def\csname N:p17/het50/day2\endcsname{1.7}%
\expandafter\def\csname I:p17/het50/day2\endcsname{[nan, nan]}%
\expandafter\def\csname Y:p17/het50/day2\endcsname{1.7}%
\expandafter\def\csname X:p17/het50/day2\endcsname{1.7}%
\expandafter\def\csname N:p17/het50/luck p50\endcsname{8.2}%
\expandafter\def\csname I:p17/het50/luck p50\endcsname{[nan, nan]}%
\expandafter\def\csname Y:p17/het50/luck p50\endcsname{5.2}%
\expandafter\def\csname X:p17/het50/luck p50\endcsname{28.1}%
\expandafter\def\csname N:p17/het50/luck p95\endcsname{34.2}%
\expandafter\def\csname I:p17/het50/luck p95\endcsname{[nan, nan]}%
\expandafter\def\csname Y:p17/het50/luck p95\endcsname{22.1}%
\expandafter\def\csname X:p17/het50/luck p95\endcsname{44.1}%
\expandafter\def\csname N:p17/het50/a0.001_k4_cal/access secrecy\endcsname{3.2}%
\expandafter\def\csname I:p17/het50/a0.001_k4_cal/access secrecy\endcsname{[2.7, 3.6]}%
\expandafter\def\csname Y:p17/het50/a0.001_k4_cal/access secrecy\endcsname{2.4}%
\expandafter\def\csname X:p17/het50/a0.001_k4_cal/access secrecy\endcsname{4.3}%
\expandafter\def\csname N:p17/het50/a0.01_k10_cal/access gap10\endcsname{10.3}%
\expandafter\def\csname I:p17/het50/a0.01_k10_cal/access gap10\endcsname{[5.8, 15.5]}%
\expandafter\def\csname Y:p17/het50/a0.01_k10_cal/access gap10\endcsname{8.4}%
\expandafter\def\csname X:p17/het50/a0.01_k10_cal/access gap10\endcsname{12.6}%
\expandafter\def\csname N:p18/het50/a0.001_k10_cal-all/access gap10\endcsname{29.8}%
\expandafter\def\csname I:p18/het50/a0.001_k10_cal-all/access gap10\endcsname{[24.7, 34.5]}%
\expandafter\def\csname Y:p18/het50/a0.001_k10_cal-all/access gap10\endcsname{16.3}%
\expandafter\def\csname X:p18/het50/a0.001_k10_cal-all/access gap10\endcsname{40.0}%
\expandafter\def\csname N:p18/het50/a0.001_k10_cal-margin0.5/access gap10\endcsname{10.7}%
\expandafter\def\csname I:p18/het50/a0.001_k10_cal-margin0.5/access gap10\endcsname{[5.1, 17.0]}%
\expandafter\def\csname Y:p18/het50/a0.001_k10_cal-margin0.5/access gap10\endcsname{0.0}%
\expandafter\def\csname X:p18/het50/a0.001_k10_cal-margin0.5/access gap10\endcsname{27.9}%
\expandafter\def\csname N:p18/het50/a0.001_k10_cal-two/access gap10\endcsname{9.1}%
\expandafter\def\csname I:p18/het50/a0.001_k10_cal-two/access gap10\endcsname{[4.4, 14.9]}%
\expandafter\def\csname Y:p18/het50/a0.001_k10_cal-two/access gap10\endcsname{0.1}%
\expandafter\def\csname X:p18/het50/a0.001_k10_cal-two/access gap10\endcsname{29.5}%
\expandafter\def\csname N:p18/het50/access one\endcsname{3.4}%
\expandafter\def\csname I:p18/het50/access one\endcsname{[1.9, 5.5]}%
\expandafter\def\csname Y:p18/het50/access one\endcsname{0.0}%
\expandafter\def\csname X:p18/het50/access one\endcsname{10.5}%
\expandafter\def\csname N:p18/het50/access secrecy\endcsname{0.1}%
\expandafter\def\csname I:p18/het50/access secrecy\endcsname{[0.0, 0.1]}%
\expandafter\def\csname Y:p18/het50/access secrecy\endcsname{0.0}%
\expandafter\def\csname X:p18/het50/access secrecy\endcsname{0.2}%
\expandafter\def\csname N:p18/het50/access share\endcsname{3.4}%
\expandafter\def\csname I:p18/het50/access share\endcsname{[1.9, 5.6]}%
\expandafter\def\csname Y:p18/het50/access share\endcsname{0.0}%
\expandafter\def\csname X:p18/het50/access share\endcsname{10.6}%
\expandafter\def\csname N:p18/het50/access fresh10\endcsname{20.2}%
\expandafter\def\csname I:p18/het50/access fresh10\endcsname{[13.8, 27.2]}%
\expandafter\def\csname Y:p18/het50/access fresh10\endcsname{0.4}%
\expandafter\def\csname X:p18/het50/access fresh10\endcsname{43.2}%
\expandafter\def\csname N:p18/het50/class Botnet Ares fresh10\endcsname{40.4}%
\expandafter\def\csname I:p18/het50/class Botnet Ares fresh10\endcsname{[27.0, 54.5]}%
\expandafter\def\csname Y:p18/het50/class Botnet Ares fresh10\endcsname{0.8}%
\expandafter\def\csname X:p18/het50/class Botnet Ares fresh10\endcsname{86.5}%
\expandafter\def\csname N:p18/het50/access static10\endcsname{3.4}%
\expandafter\def\csname I:p18/het50/access static10\endcsname{[1.9, 5.6]}%
\expandafter\def\csname Y:p18/het50/access static10\endcsname{0.0}%
\expandafter\def\csname X:p18/het50/access static10\endcsname{10.6}%
\expandafter\def\csname N:p18/het50/class Botnet Ares static10\endcsname{6.8}%
\expandafter\def\csname I:p18/het50/class Botnet Ares static10\endcsname{[3.5, 10.8]}%
\expandafter\def\csname Y:p18/het50/class Botnet Ares static10\endcsname{0.1}%
\expandafter\def\csname X:p18/het50/class Botnet Ares static10\endcsname{21.3}%
\expandafter\def\csname N:p18/het50/access fresh100\endcsname{44.2}%
\expandafter\def\csname I:p18/het50/access fresh100\endcsname{[35.0, 49.5]}%
\expandafter\def\csname Y:p18/het50/access fresh100\endcsname{3.4}%
\expandafter\def\csname X:p18/het50/access fresh100\endcsname{50.0}%
\expandafter\def\csname N:p18/het50/access static100\endcsname{3.4}%
\expandafter\def\csname I:p18/het50/access static100\endcsname{[1.9, 5.6]}%
\expandafter\def\csname Y:p18/het50/access static100\endcsname{0.0}%
\expandafter\def\csname X:p18/het50/access static100\endcsname{10.6}%
\expandafter\def\csname N:p18/het50/access keyed1\endcsname{3.4}%
\expandafter\def\csname I:p18/het50/access keyed1\endcsname{[1.9, 5.6]}%
\expandafter\def\csname Y:p18/het50/access keyed1\endcsname{0.0}%
\expandafter\def\csname X:p18/het50/access keyed1\endcsname{10.6}%
\expandafter\def\csname N:p18/het50/access keyed10\endcsname{20.3}%
\expandafter\def\csname I:p18/het50/access keyed10\endcsname{[13.9, 27.2]}%
\expandafter\def\csname Y:p18/het50/access keyed10\endcsname{0.4}%
\expandafter\def\csname X:p18/het50/access keyed10\endcsname{43.3}%
\expandafter\def\csname N:p18/het50/access keyed100\endcsname{44.2}%
\expandafter\def\csname I:p18/het50/access keyed100\endcsname{[35.0, 49.5]}%
\expandafter\def\csname Y:p18/het50/access keyed100\endcsname{3.4}%
\expandafter\def\csname X:p18/het50/access keyed100\endcsname{50.0}%
\expandafter\def\csname N:p18/het50/access camp n1000 r99 fresh\endcsname{0.0}%
\expandafter\def\csname I:p18/het50/access camp n1000 r99 fresh\endcsname{[0.0, 0.0]}%
\expandafter\def\csname Y:p18/het50/access camp n1000 r99 fresh\endcsname{0.0}%
\expandafter\def\csname X:p18/het50/access camp n1000 r99 fresh\endcsname{0.0}%
\expandafter\def\csname N:p18/het50/access camp n1000 r200 static-fresh\endcsname{3.4}%
\expandafter\def\csname I:p18/het50/access camp n1000 r200 static-fresh\endcsname{[1.9, 5.6]}%
\expandafter\def\csname Y:p18/het50/access camp n1000 r200 static-fresh\endcsname{0.0}%
\expandafter\def\csname X:p18/het50/access camp n1000 r200 static-fresh\endcsname{10.6}%
\expandafter\def\csname N:p18/het50/access B1 fresh10\endcsname{17.6}%
\expandafter\def\csname I:p18/het50/access B1 fresh10\endcsname{[11.7, 24.3]}%
\expandafter\def\csname Y:p18/het50/access B1 fresh10\endcsname{0.1}%
\expandafter\def\csname X:p18/het50/access B1 fresh10\endcsname{40.5}%
\expandafter\def\csname N:p18/het50/access sur one\endcsname{2.4}%
\expandafter\def\csname I:p18/het50/access sur one\endcsname{[1.3, 3.8]}%
\expandafter\def\csname Y:p18/het50/access sur one\endcsname{0.0}%
\expandafter\def\csname X:p18/het50/access sur one\endcsname{7.9}%
\expandafter\def\csname N:p18/het50/access sur fresh10\endcsname{16.8}%
\expandafter\def\csname I:p18/het50/access sur fresh10\endcsname{[10.1, 23.8]}%
\expandafter\def\csname Y:p18/het50/access sur fresh10\endcsname{0.1}%
\expandafter\def\csname X:p18/het50/access sur fresh10\endcsname{40.5}%
\expandafter\def\csname N:p18/het50/access sur static10\endcsname{2.5}%
\expandafter\def\csname I:p18/het50/access sur static10\endcsname{[1.4, 3.9]}%
\expandafter\def\csname Y:p18/het50/access sur static10\endcsname{0.0}%
\expandafter\def\csname X:p18/het50/access sur static10\endcsname{7.9}%
\expandafter\def\csname N:p18/het50/fpr\endcsname{0.1}%
\expandafter\def\csname I:p18/het50/fpr\endcsname{[nan, nan]}%
\expandafter\def\csname Y:p18/het50/fpr\endcsname{0.1}%
\expandafter\def\csname X:p18/het50/fpr\endcsname{0.2}%
\expandafter\def\csname N:p18/het50/fpr_full\endcsname{0.1}%
\expandafter\def\csname I:p18/het50/fpr_full\endcsname{[nan, nan]}%
\expandafter\def\csname Y:p18/het50/fpr_full\endcsname{0.1}%
\expandafter\def\csname X:p18/het50/fpr_full\endcsname{0.2}%
\expandafter\def\csname N:p18/het50/agree1\endcsname{99.0}%
\expandafter\def\csname I:p18/het50/agree1\endcsname{[nan, nan]}%
\expandafter\def\csname Y:p18/het50/agree1\endcsname{91.4}%
\expandafter\def\csname X:p18/het50/agree1\endcsname{100.0}%
\expandafter\def\csname N:p18/het50/agree2\endcsname{100.0}%
\expandafter\def\csname I:p18/het50/agree2\endcsname{[nan, nan]}%
\expandafter\def\csname Y:p18/het50/agree2\endcsname{99.8}%
\expandafter\def\csname X:p18/het50/agree2\endcsname{100.0}%
\expandafter\def\csname N:p18/het50/agree5\endcsname{88.9}%
\expandafter\def\csname I:p18/het50/agree5\endcsname{[nan, nan]}%
\expandafter\def\csname Y:p18/het50/agree5\endcsname{77.3}%
\expandafter\def\csname X:p18/het50/agree5\endcsname{99.8}%
\expandafter\def\csname N:p18/het50/a0.001_k15_cal/access fresh10\endcsname{4.7}%
\expandafter\def\csname I:p18/het50/a0.001_k15_cal/access fresh10\endcsname{[1.0, 10.1]}%
\expandafter\def\csname Y:p18/het50/a0.001_k15_cal/access fresh10\endcsname{0.0}%
\expandafter\def\csname X:p18/het50/a0.001_k15_cal/access fresh10\endcsname{23.5}%
\expandafter\def\csname N:p18/het50/a0.001_k1_cal/access secrecy\endcsname{2.1}%
\expandafter\def\csname I:p18/het50/a0.001_k1_cal/access secrecy\endcsname{[1.0, 3.3]}%
\expandafter\def\csname Y:p18/het50/a0.001_k1_cal/access secrecy\endcsname{0.3}%
\expandafter\def\csname X:p18/het50/a0.001_k1_cal/access secrecy\endcsname{5.7}%
\expandafter\def\csname N:p18/het50/a0.001_k4_cal/access fresh10\endcsname{52.9}%
\expandafter\def\csname I:p18/het50/a0.001_k4_cal/access fresh10\endcsname{[46.6, 58.2]}%
\expandafter\def\csname Y:p18/het50/a0.001_k4_cal/access fresh10\endcsname{30.2}%
\expandafter\def\csname X:p18/het50/a0.001_k4_cal/access fresh10\endcsname{66.5}%
\expandafter\def\csname N:p18/het50/a0.01_k10_cal/access gap10\endcsname{0.1}%
\expandafter\def\csname I:p18/het50/a0.01_k10_cal/access gap10\endcsname{[0.0, 0.1]}%
\expandafter\def\csname Y:p18/het50/a0.01_k10_cal/access gap10\endcsname{0.0}%
\expandafter\def\csname X:p18/het50/a0.01_k10_cal/access gap10\endcsname{0.2}%
\expandafter\def\csname N:audit/p17/het50/_fpr trees\endcsname{0.5}%
\expandafter\def\csname I:audit/p17/het50/_fpr trees\endcsname{}%
\expandafter\def\csname Y:audit/p17/het50/_fpr trees\endcsname{0.5}%
\expandafter\def\csname X:audit/p17/het50/_fpr trees\endcsname{0.5}%
\expandafter\def\csname N:audit/p17/het50/access full\endcsname{26.5}%
\expandafter\def\csname I:audit/p17/het50/access full\endcsname{[8.9, 45.0]}%
\expandafter\def\csname Y:audit/p17/het50/access full\endcsname{22.3}%
\expandafter\def\csname X:audit/p17/het50/access full\endcsname{44.0}%
\expandafter\def\csname N:audit/p17/het50/class Botnet full\endcsname{44.6}%
\expandafter\def\csname I:audit/p17/het50/class Botnet full\endcsname{[0.0, 81.2]}%
\expandafter\def\csname Y:audit/p17/het50/class Botnet full\endcsname{33.0}%
\expandafter\def\csname X:audit/p17/het50/class Botnet full\endcsname{97.0}%
\expandafter\def\csname N:audit/p17/het50/class SSH-Patator full\endcsname{34.8}%
\expandafter\def\csname I:audit/p17/het50/class SSH-Patator full\endcsname{[0.0, 70.0]}%
\expandafter\def\csname Y:audit/p17/het50/class SSH-Patator full\endcsname{34.0}%
\expandafter\def\csname X:audit/p17/het50/class SSH-Patator full\endcsname{35.0}%
\expandafter\def\csname N:audit/p17/het50/access fresh10\endcsname{48.0}%
\expandafter\def\csname I:audit/p17/het50/access fresh10\endcsname{[37.0, 59.8]}%
\expandafter\def\csname Y:audit/p17/het50/access fresh10\endcsname{39.5}%
\expandafter\def\csname X:audit/p17/het50/access fresh10\endcsname{56.5}%
\expandafter\def\csname N:audit/p17/het50/access audited\endcsname{15.8}%
\expandafter\def\csname I:audit/p17/het50/access audited\endcsname{[2.0, 29.6]}%
\expandafter\def\csname Y:audit/p17/het50/access audited\endcsname{11.3}%
\expandafter\def\csname X:audit/p17/het50/access audited\endcsname{20.2}%
\expandafter\def\csname N:audit/p17/het50/class Botnet audited\endcsname{12.9}%
\expandafter\def\csname I:audit/p17/het50/class Botnet audited\endcsname{[0.0, 30.5]}%
\expandafter\def\csname Y:audit/p17/het50/class Botnet audited\endcsname{0.0}%
\expandafter\def\csname X:audit/p17/het50/class Botnet audited\endcsname{26.6}%
\expandafter\def\csname N:audit/p17/het50/class SSH-Patator audited\endcsname{34.4}%
\expandafter\def\csname I:audit/p17/het50/class SSH-Patator audited\endcsname{[0.0, 69.0]}%
\expandafter\def\csname Y:audit/p17/het50/class SSH-Patator audited\endcsname{34.0}%
\expandafter\def\csname X:audit/p17/het50/class SSH-Patator audited\endcsname{35.0}%
\expandafter\def\csname N:audit/p17/het50/access audited held\endcsname{25.7}%
\expandafter\def\csname I:audit/p17/het50/access audited held\endcsname{[8.4, 43.4]}%
\expandafter\def\csname Y:audit/p17/het50/access audited held\endcsname{22.8}%
\expandafter\def\csname X:audit/p17/het50/access audited held\endcsname{35.9}%
\expandafter\def\csname N:audit/p17/het50/access top fresh10\endcsname{20.2}%
\expandafter\def\csname I:audit/p17/het50/access top fresh10\endcsname{[4.8, 37.1]}%
\expandafter\def\csname Y:audit/p17/het50/access top fresh10\endcsname{17.0}%
\expandafter\def\csname X:audit/p17/het50/access top fresh10\endcsname{22.9}%
\expandafter\def\csname N:audit/p17/het50/access stacked\endcsname{14.1}%
\expandafter\def\csname I:audit/p17/het50/access stacked\endcsname{[1.3, 28.1]}%
\expandafter\def\csname Y:audit/p17/het50/access stacked\endcsname{11.3}%
\expandafter\def\csname X:audit/p17/het50/access stacked\endcsname{20.7}%
\expandafter\def\csname N:audit/p17/het50/access trees\endcsname{19.1}%
\expandafter\def\csname I:audit/p17/het50/access trees\endcsname{[4.1, 35.5]}%
\expandafter\def\csname Y:audit/p17/het50/access trees\endcsname{11.7}%
\expandafter\def\csname X:audit/p17/het50/access trees\endcsname{24.3}%
\expandafter\def\csname N:audit/p17/het50/access networks\endcsname{66.4}%
\expandafter\def\csname I:audit/p17/het50/access networks\endcsname{[57.6, 75.2]}%
\expandafter\def\csname Y:audit/p17/het50/access networks\endcsname{47.0}%
\expandafter\def\csname X:audit/p17/het50/access networks\endcsname{99.0}%
\expandafter\def\csname N:audit/p17/het50/access full - audited\endcsname{10.7}%
\expandafter\def\csname I:audit/p17/het50/access full - audited\endcsname{[3.0, 20.5]}%
\expandafter\def\csname Y:audit/p17/het50/access full - audited\endcsname{2.3}%
\expandafter\def\csname X:audit/p17/het50/access full - audited\endcsname{31.9}%
\expandafter\def\csname N:audit/p17/het50/access full - audited held\endcsname{0.8}%
\expandafter\def\csname I:audit/p17/het50/access full - audited held\endcsname{[-1.0, 2.9]}%
\expandafter\def\csname Y:audit/p17/het50/access full - audited held\endcsname{-1.1}%
\expandafter\def\csname X:audit/p17/het50/access full - audited held\endcsname{8.1}%
\expandafter\def\csname N:audit/p17/het50/access full - stacked held\endcsname{5.2}%
\expandafter\def\csname I:audit/p17/het50/access full - stacked held\endcsname{[0.6, 10.9]}%
\expandafter\def\csname Y:audit/p17/het50/access full - stacked held\endcsname{0.0}%
\expandafter\def\csname X:audit/p17/het50/access full - stacked held\endcsname{20.0}%
\expandafter\def\csname N:audit/p17/het50/access audited - stacked\endcsname{1.6}%
\expandafter\def\csname I:audit/p17/het50/access audited - stacked\endcsname{[-1.4, 6.3]}%
\expandafter\def\csname Y:audit/p17/het50/access audited - stacked\endcsname{-8.6}%
\expandafter\def\csname X:audit/p17/het50/access audited - stacked\endcsname{8.9}%
\expandafter\def\csname N:audit/p17/het50/access full - trees\endcsname{7.4}%
\expandafter\def\csname I:audit/p17/het50/access full - trees\endcsname{[2.0, 13.5]}%
\expandafter\def\csname Y:audit/p17/het50/access full - trees\endcsname{0.7}%
\expandafter\def\csname X:audit/p17/het50/access full - trees\endcsname{19.7}%
\expandafter\def\csname N:audit/p17/het50/access trees - audited\endcsname{3.3}%
\expandafter\def\csname I:audit/p17/het50/access trees - audited\endcsname{[0.0, 9.7]}%
\expandafter\def\csname Y:audit/p17/het50/access trees - audited\endcsname{-2.7}%
\expandafter\def\csname X:audit/p17/het50/access trees - audited\endcsname{12.2}%
\expandafter\def\csname N:audit/p17/het50/access random - full\endcsname{3.6}%
\expandafter\def\csname I:audit/p17/het50/access random - full\endcsname{[0.9, 6.7]}%
\expandafter\def\csname Y:audit/p17/het50/access random - full\endcsname{-4.3}%
\expandafter\def\csname X:audit/p17/het50/access random - full\endcsname{7.9}%
\expandafter\def\csname N:audit/p18/het50/_ties held\endcsname{98.3}%
\expandafter\def\csname I:audit/p18/het50/_ties held\endcsname{}%
\expandafter\def\csname Y:audit/p18/het50/_ties held\endcsname{94.5}%
\expandafter\def\csname X:audit/p18/het50/_ties held\endcsname{99.9}%
\expandafter\def\csname N:audit/p18/het50/access fresh10\endcsname{22.2}%
\expandafter\def\csname I:audit/p18/het50/access fresh10\endcsname{[14.8, 30.0]}%
\expandafter\def\csname Y:audit/p18/het50/access fresh10\endcsname{0.9}%
\expandafter\def\csname X:audit/p18/het50/access fresh10\endcsname{44.4}%
\expandafter\def\csname N:audit/p18/het50/access audited\endcsname{1.1}%
\expandafter\def\csname I:audit/p18/het50/access audited\endcsname{[0.1, 3.0]}%
\expandafter\def\csname Y:audit/p18/het50/access audited\endcsname{0.0}%
\expandafter\def\csname X:audit/p18/het50/access audited\endcsname{6.7}%
\expandafter\def\csname N:audit/p18/het50/access top fresh10\endcsname{4.5}%
\expandafter\def\csname I:audit/p18/het50/access top fresh10\endcsname{[0.8, 10.2]}%
\expandafter\def\csname Y:audit/p18/het50/access top fresh10\endcsname{0.0}%
\expandafter\def\csname X:audit/p18/het50/access top fresh10\endcsname{17.0}%
\expandafter\def\csname N:audit/p18/het50/access networks\endcsname{6.1}%
\expandafter\def\csname I:audit/p18/het50/access networks\endcsname{[0.0, 17.8]}%
\expandafter\def\csname Y:audit/p18/het50/access networks\endcsname{0.0}%
\expandafter\def\csname X:audit/p18/het50/access networks\endcsname{50.0}%
\expandafter\def\csname N:audit/p18/het50/access random - full\endcsname{4.3}%
\expandafter\def\csname I:audit/p18/het50/access random - full\endcsname{[2.1, 7.2]}%
\expandafter\def\csname Y:audit/p18/het50/access random - full\endcsname{0.1}%
\expandafter\def\csname X:audit/p18/het50/access random - full\endcsname{12.4}%
\def\FloorPools{7}\def\FloorLow{97.7}\def\FloorWorst{0.83}\def\FloorMax{716}\def\FloorMin{20}\def\PiLow{37}\def\PiHigh{99}

\begin{document}
\title{Chance or Volume: What Redrawing a Random\\ Committee Buys in Intrusion Detection}
\author{\IEEEauthorblockN{Md Sultanul Arifin\IEEEauthorrefmark{1}\IEEEauthorrefmark{3}, Redwanul Karim\IEEEauthorrefmark{2} and Md Shohrab Hossain\IEEEauthorrefmark{2}}
\IEEEauthorblockA{\IEEEauthorrefmark{1}Virginia Tech, USA\\
\IEEEauthorrefmark{2}Department of Computer Science and Engineering, Bangladesh University of Engineering and Technology, Bangladesh\\
\IEEEauthorrefmark{3}Corresponding author: sultanularifin@vt.edu}}
\maketitle
\begin{abstract}
Moving-target defenses for intrusion detection keep a pool of models and let a fresh random committee judge each flow. Evaluations of such defenses usually give the attacker one attempt per input, but password guessing and botnet traffic consist of many. We ask what redrawing the committee buys against an attacker who can retry. Compared with one secret committee that never changes, redrawing raises the chance that at least one flow stays undetected and leaves the expected share of undetected flows almost unchanged. It can therefore help only against campaigns that need many flows. We measure both sides on corrected versions of CIC-IDS2017 and CSE-CIC-IDS2018. The attacker pads and splits packets within protocol limits, all actions in this small set are searched, and all 184{,}756 committees are enumerated. For a mixed pool of networks, trees and linear models, the chance that one of ten attempts stays undetected is \N{p17/het50/access static10}\% with a static and \N{p17/het50/access fresh10}\% with a fresh committee in 2017, and \N{p18/het50/access static10}\% against \N{p18/het50/access fresh10}\% in 2018, where one botnet causes the whole difference. When 1{,}000 flows must pass and 200 alerts are tolerated, fresh draws are safer by \N{p17/het50/access camp n1000 r200 static-fresh} and \N{p18/het50/access camp n1000 r200 static-fresh} points. For password guessing, however, they are never better than simply letting all twenty members vote. In the mixed pools the full vote is evaded less often than a random committee, and in 2017 the eight tree models alone do better still, a comparison we made after seeing the data. Randomness over a pool should be compared with these plain alternatives before it is deployed.
\end{abstract}

\section{Introduction}
A moving-target defense for machine learning changes the model that answers. In network intrusion detection the usual construction trains a pool of classifiers and lets a random subset vote on each input~\cite{izmailov,hybridmtd,peng}. The attacker must then fool a committee it cannot see. HybridMTD, for example, selects four models from a pool of ten for every input and reports robustness gains on KDD and other datasets~\cite{hybridmtd}. Its evaluation crafts each adversarial example once.

An attacker on a network is rarely limited to one flow. In the captures we study, one host sends 2{,}961 SSH password-guessing flows in 2017 and another sends 94{,}197 in 2018. If every flow meets a new committee, every flow is also a new chance to meet a lenient one. Lucas et al.~\cite{lucas} described this effect for randomized image classifiers and advised against randomness.

That advice is incomplete for a network defender, because attackers want different things. A botnet needs one command to arrive. A password guesser needs thousands of guesses to arrive, and a single one is worth almost nothing. We separate two questions. What is the chance that something stays undetected? How much does? A secret committee that is drawn once and kept, and one that is redrawn per flow, answer them very differently.

\begin{figure}[!t]
\centering
\includegraphics[width=\columnwidth]{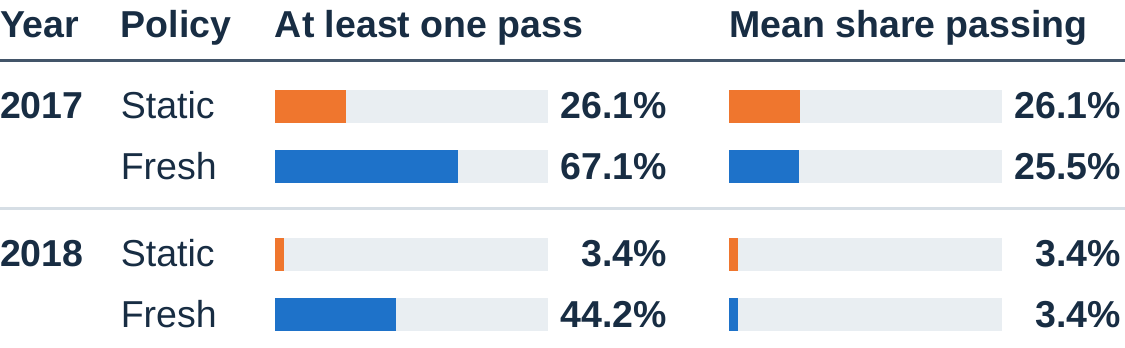}
\caption{Over 100 attempts, redrawing per flow raises the chance of at least one pass but barely changes the mean share passing. Bars show access-class averages for the mixed pool. One botnet accounts for the entire 2018 gap.}
\label{f:overview}
\end{figure}

Figure~\ref{f:overview} shows the difference over 100 attempts. In 2018 the chance of a first success rises from \N{p18/het50/access static100}\% to \N{p18/het50/access fresh100}\%, yet both policies let through about \N{p18/het50/access share}\% of flows on average.

Our contributions are as follows.
\begin{itemize}
\item \textbf{An account of what redrawing changes.} Over a long campaign, redrawing leaves the expected share of undetected flows almost unchanged, up to the value of knowing the committee (Proposition~\ref{p:share}). It turns the risk that one committee fails on everything into a steady leak. We give the exact comparison for a campaign that needs $n$ flows and tolerates $r$ alerts (Proposition~\ref{p:campaign}) and for committees keyed to the source address.
\item \textbf{A floor under random committees.} If $k$ divides $N$ and all committees use the pool's threshold, at least a fraction $k/N$ of them miss any flow that the full pool misses (Theorem~\ref{t:floor}). The proof is a classical averaging argument. We give the version for separate thresholds and check it on real pools.
\item \textbf{Exact measurement.} We search every action in a protocol-constrained set, enumerate all 184{,}756 committees of ten out of twenty, and calibrate each to the same false-positive rate (FPR). We test the feature model of the actions on packets captured from real SSH logins.
\item \textbf{Plain baselines and equal information.} We compare random committees with the full vote and with single model types. Where known attacks are used to choose a committee, to weight the full pool or to restrict the redraw, every design gets the same attacked flows, and whole attack families are withheld in a second test.
\end{itemize}

\section{Setting}
\subsection{Detector}
A pool holds $N=20$ models. Member $j$ gives flow $x$ a score $s_j(x)$, larger meaning more malicious. A committee $S$ of $k$ members raises an alert when its mean score exceeds a threshold $\tau_S$, chosen so that every committee has the same FPR on benign calibration traffic. We compare four policies.
\begin{itemize}
\item \emph{All 20.} Every member scores every flow. This is deterministic and costs $N/k$ times as many evaluations as the other policies.
\item \emph{Static.} One committee is drawn uniformly, kept secret and never changed.
\item \emph{Fresh.} Each flow gets an independent uniform committee.
\item \emph{Keyed.} The committee is a pseudorandom function of a secret and the source address, so flows from one address share a committee.
\end{itemize}
Static, fresh and keyed policies have the same alert probability on any single flow. They differ in the dependence between flows.

\subsection{Attacker}
The attacker has a \emph{toolbox} of $B$ flows that serve its purpose and may modify each one with an action from a finite set. We write $\mathcal A$ for all (flow, action) pairs. The \emph{pool-aware} attacker knows every member and threshold but not the draw. The \emph{surrogate} attacker trains its own pool on other data. The detector uses statistics of complete flows. It cannot stop a flow in progress, so an attempt \emph{passes} if it raises no alert. We assume that the attacker learns which attempts raised alerts, for example because a source is blocked or an account is locked soon after. This favors the attacker. After an attempt passes, the attacker may resend it.

Attacks have different units of success. We call password guessing and botnet control \emph{access} classes, and report floods separately. For access classes we vary the number $n$ of flows that must pass from 1 to 1{,}000. A small $n$ describes an attacker for whom any alert reveals the intrusion once it succeeds, and a large $n$ a long guessing campaign. An alert may trigger a response, and we vary the number $r$ of alerts the attacker can afford.

\section{Theory}\label{s:theory}
For $a\in\mathcal A$ let $q(a)=\Pr_S[S\text{ misses }a]$ for a uniform committee and $q^\star=\max_aq(a)$. Let $U=\Pr_S[\exists a:S\text{ misses }a]$. This is the success probability of an attacker who knows a static committee exactly.

\subsection{Chance: the first success}
Let $F(m)$ and $P(m)$ be the attacker's best probability of at least one success in $m$ attempts against fresh and static draws. Until its first success the attacker has only seen failures, so adaptive plans reduce to fixed sequences. Fresh draws give $F(m)=1-(1-q^\star)^m$. Against a static draw, a plan $A$ succeeds with probability $\Pr_S[\bigcup_{a\in A}\{S\text{ misses }a\}]$, hence
\begin{equation}\label{e:static}
q^\star\le P(m)\le\min\{U,mq^\star\}.
\end{equation}
The comparison of a union with its value under independence is known as the correlation gap~\cite{agrawal,yan}. It gives $F(m)\ge(1-1/e)P(m)$, so fresh draws are never much better for the defender on this measure. They can be far worse, because $F(m)\to1$ whenever $q^\star>0$ while $P(m)\le U$. The second half is the observation of Lucas et al.~\cite{lucas}.

\subsection{Volume: the share that passes}
\begin{proposition}\label{p:share}
Let $V_m$ be the largest expected share of $m$ attempts that pass. Against fresh draws $V_m=q^\star$ for every $m$. Against a static committee $q^\star\le V_m\le U$, and $V_m\to U$ as $m$ grows.
\end{proposition}
\begin{proof}
Each fresh attempt passes with probability at most $q^\star$ whatever the history, with equality for the best action. Against a static committee, repeating the best action gives $q^\star$ in expectation. No attempt passes unless the committee misses some action, which gives the bound $U$. An attacker that tries all $|\mathcal A|$ actions and then repeats one that passed loses at most $|\mathcal A|/m$.
\end{proof}
If $U-q^\star$ is small, both policies let through almost the same expected volume. For a given toolbox, a static committee passes nearly everything with probability about $q^\star$ and nearly nothing otherwise. Fresh draws pass a share of about $q^\star$ in every long campaign. Without feedback the attacker cannot adapt, and the expected share is $q^\star$ under both policies.

\begin{figure}[!t]
\centering
\includegraphics[width=\columnwidth]{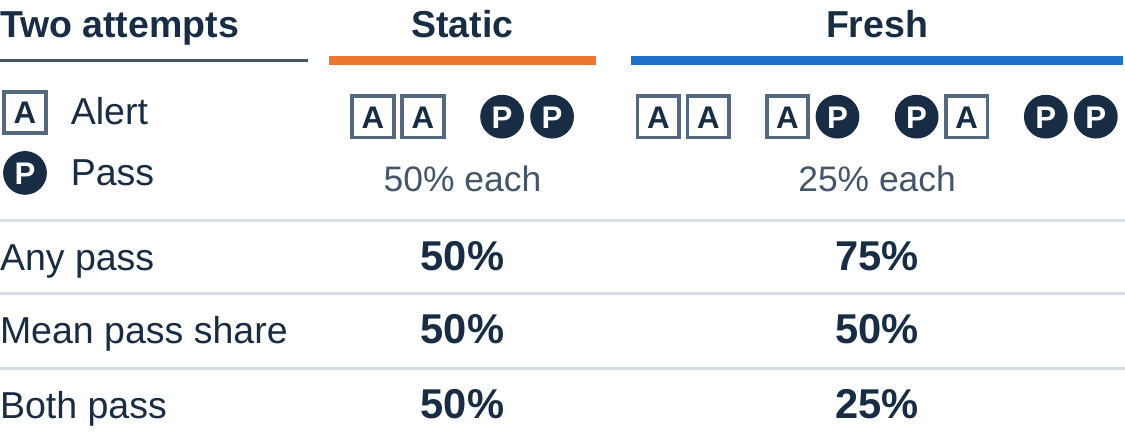}
\caption{Two attempts with the same flow, assuming half the committees miss it. Each pair shows the two decisions in order. Redrawing raises the chance of at least one pass but lowers the chance of two.}
\label{f:example}
\end{figure}

\subsection{Campaigns under an alert budget}
In Figure~\ref{f:example}, the safer policy depends on how many flows must pass. Suppose the attacker needs $n$ flows through before alert $r+1$ and may replay any flow.
\begin{proposition}\label{p:campaign}
The best success probability is $\Pr[\mathrm{Bin}(n+r,q^\star)\ge n]$ against fresh draws and $P(r+1)$ against a static committee.
\end{proposition}
\begin{proof}
With fresh draws attempts are independent and each passes with probability at most $q^\star$. The $n$th success precedes failure $r+1$ exactly when $n+r$ attempts contain at least $n$ successes. A static committee answers replays identically, so the campaign succeeds if and only if one of the first $r+1$ attempts does.
\end{proof}
Fresh draws are safer when the first quantity is smaller. For large $n$ the binomial concentrates, and the first quantity rises from near 0 to near 1 around
\begin{equation}\label{e:rule}
r\approx n(1-q^\star)/q^\star ,
\end{equation}
the number of alerts that $n$ successes are expected to cost. For small $n$ the switch comes much earlier, and at $n=1$ fresh draws are worse from the first tolerated alert when $U=q^\star$. The exact expressions should then be used. All of this is per toolbox. An average over toolboxes with very different $q^\star$ need not switch at the value of \eqref{e:rule} for the average.

\subsection{Committees inherit the pool's failures}
The quantities above hold for any randomized classifier. Committees have more structure, since the pool's mean score is an average of committee means.
\begin{theorem}\label{t:floor}
Let $k$ divide $N$ and let the full pool alert when its mean score exceeds $\tau$. Let $\pi$ be the fraction of partitions of the pool into $N/k$ committees whose thresholds average at least $\tau$. If the full pool misses $a$, then $q(a)\ge\pi k/N$. If all committees use the threshold $\tau$, then $\pi=1$, and the bound $k/N$ is attained.
\end{theorem}
\begin{proof}
Draw a uniform partition of the pool into $c=N/k$ committees. Their means average to the pool mean, which is at most $\tau$. If their thresholds average at least $\tau$, then at least one committee has mean at most its threshold and misses $a$. The expected number of missing committees is thus at least $\pi$. Each committee in the partition is uniform, so this expectation is $c\,q(a)$, and $q(a)\ge\pi/c$. For attainment take the common threshold $\tau=0$, one member with score $-N$ and all others with score $1$. Only committees containing that member miss.
\end{proof}
The counting step is the divisible case of a result by Manickam and Singhi on nonnegative partial sums~\cite{ms}. Divisibility is needed: for $N=20$, $k=15$, one score of 19 and nineteen of $-1$, the pool misses at threshold 0 but only a quarter of committees do. Majority votes of hard decisions are covered by taking 0/1 scores and the threshold $1/2$. The theorem says nothing about flows that the full pool detects.

It follows that $m$ fresh attempts succeed on any flow the pool misses with probability at least $1-(1-\pi k/N)^m$, which is 0.97 for $m=5$, $k=N/2$ and $\pi=1$. Randomizing over a pool delays the pool's own failures and does not remove them. The number $\pi$ depends only on thresholds, so a defender can compute it before any attack.

\subsection{Keyed draws}
Suppose the attacker controls $g$ addresses, each with its own independent static committee, and makes $m_i$ attempts from address $i$. The best probability of one success is $1-\prod_{i=1}^g(1-P(m_i))$. For volume, keying is worse than both other policies. The attacker probes from every address until one meets a committee that misses, and then sends everything from there. The long-run share that passes tends to $1-(1-U)^g$, compared with $q^\star$ for fresh draws and at most $U$ for one static committee. Likewise, a campaign for any $n$ succeeds with probability $1-(1-P((r+1)/g))^g$ if $r+1$ probes are spread evenly over the addresses.

\section{Evaluation design}
\subsection{Data}
We use the corrected releases of CIC-IDS2017 and CSE-CIC-IDS2018 by Liu et al.~\cite{liu}, which repair flow construction and labels in the originals~\cite{cic,engelen}. We use all five days of 2017 and four days of 2018 (14, 16 and 21 February, 2 March), keeping a random quarter of benign flows and at most 400{,}000 flows per class and day in the latter. The releases mark attempted attacks that had no malicious effect. Counting them as benign, as their authors allow, would make 298{,}874 failed FTP password-guessing flows about a quarter of the benign training data for 2018. We remove attempted attacks everywhere.

\begin{figure}[!t]
\centering
\includegraphics[width=\columnwidth]{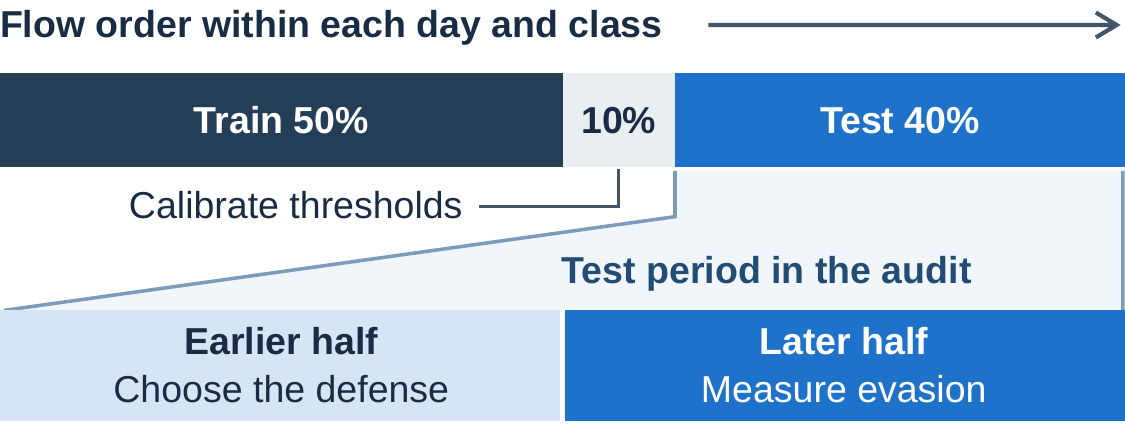}
\caption{The main comparison uses the entire test period. For the audit in Section~\ref{s:audited}, defenders see only the earlier half before we evaluate them on the later half.}
\label{f:split}
\end{figure}

Within each day and class (Figure~\ref{f:split}), the first 50\% of flows by time form the training period, the next 10\% calibrate thresholds and the last 40\% are for testing. Training uses at most 500{,}000 benign flows and 40{,}000 flows per attack class, of which a random 20\% is reserved for the surrogate attacker. Addresses, ports and timestamps are not features. This split keeps later flows of a campaign out of training. It does not test unseen tools, so we interpret differences between policies and not absolute detection rates.

We evaluate 250 random test flows from every attack class with at least 200, which excludes the web attacks, Heartbleed and infiltration in 2017. The access classes are FTP and SSH password guessing and a botnet in 2017, and SSH password guessing and a botnet in 2018. Port scans are excluded because 92--99\% of their test vectors also occur in training. Classes have equal weight in averages.

The traffic is repetitive. Ignoring timing, the 250 flows of the 2018 botnet have only three distinct feature vectors, and those of the 2017 botnet 33. The share of the later half of the test flows whose vector already occurs in the earlier half is 98\% and 93\% for the two botnets, 81\% and 71\% for SSH and 25\% for FTP. We return to this when we interpret the results on later flows.

\subsection{Actions and packet replay}\label{s:actions}
The attacker changes only packets it sends. It can \emph{pad} each forward data packet by up to 1{,}024 bytes (ten levels) and \emph{split} each data packet of a TCP flow into two or four segments. Protocols restrict padding. FTP commands are plain text and cannot be padded. SSH padding comes in cipher blocks and is limited to 255 bytes~\cite{rfc}, so we allow 16, 32, 64 and 128. HTTP requests can carry header padding. Packets must stay within 1{,}448 bytes. An \emph{extended} set of 320 actions adds splits into eight segments and slowing by a factor of up to 16, and serves as an ablation.

Every affected feature is recomputed from recorded statistics. Padding $d$ of $n_f$ forward packets by $p$ bytes changes the sum of lengths from $T$ to $T+dp$ and the sum of squares from $Q$ to $Q+2pT+dp^2$. Both $T$ and $Q$ follow from the recorded count, mean and deviation, and they determine all size and rate features. Splitting changes counts, including those of PSH flags, extremes and second moments in closed form. Three groups of features that cannot be recomputed (bulk, subflow and total TCP time) are withheld from the detectors. Under the null action the formulas reproduce all recorded features of all flows. On synthetic packet lists passed through a reference exporter, padding matches exactly and splitting to within $5\times10^{-5}$.

Real endpoints react to modified traffic, so we also replayed it. Failed SSH password guesses ran between an unmodified OpenSSH client and server through a proxy on the attacker's side that splits or delays the client's segments, with 3\,ms emulated delay in a private network namespace. We captured the packets, computed all detector features from them, and compared the result with predictions made from an unmodified capture. Errors below are the largest median error of any feature over 20 logins, in $\log(1+x)$ units, the scale the detectors use. For features other than times and rates, an unmodified repeat gives 0, two segments 0.19, four segments 0.53 and eight segments 1.91, since TCP partly merges very small parts and the server sends more acknowledgments. For times and rates, the repeat gives 0.22, two and four segments 0.40 and 0.48, and fourfold slowing 2.19, because the attacker cannot stretch the server's own delays. We therefore keep two and four segments in the main set and the rest in the extended set.

The detectors' decisions show whether these errors matter. The 2018 mixed pools detect our logins, although client and server are other versions than in the dataset. Averaged over committees, they miss 2.5\% of the unmodified captures. For two and four segments, \N{p18/het50/agree1}\% and \N{p18/het50/agree2}\% of decisions agree between captured and predicted flows. For fourfold slowing the agreement is \N{p18/het50/agree5}\%. The 2017 mixed pools miss all of our logins, modified or not, so decisions cannot test the feature model there. The guessing flows of 2017 last twelve seconds in the median and ours a fifth of a second. A detector trained on that campaign does not recognize a faster one. Padding cannot be added from outside the encryption. We tested it on 40 HTTP request sequences, where predicted features matched the captured ones as closely as an unmodified repeat did.

\subsection{Pools, calibration and enumeration}
\emph{MLP} pools hold twenty networks with one hidden layer of 128 units, each seeing a random 90\% or 50\% of the features. \emph{Mixed} pools combine eight such networks, four logistic regressions and eight boosted-tree models on 50\% shares. \emph{Hardened} pools are 50\% MLPs trained with random actions from the extended set applied to half of the malicious flows. Every configuration is trained with ten seeds per dataset.

We shift and scale each member so that its own 0.1\% FPR threshold is zero and its benign scores have unit variance. Every committee then receives its own threshold at 0.1\% FPR on the calibration flows. On test traffic the mixed pool has \N{p17/het50/fpr_full}\% FPR in 2017 and \N{p18/het50/fpr_full}\% in 2018, and random committees \N{p17/het50/fpr}\% and \N{p18/het50/fpr}\%. The 2017 excess comes from single days. On Thursday the FPR is \N{p17/het50/day2}\%, and on the other days it stays below \N{p17/het50/day0}\%.\footnote{Days are in file order, so the bound is the value for Friday.}

For every flow and action we compare the mean scores of all $\binom{20}{10}$ committees with their thresholds. This gives $q$ and $U$ without sampling error. For static plans we use the greedy sequence of flows, each with its best action. It is a lower bound on $P(m)$, and $U$ is an upper bound. We stop after 100 attempts and reuse that value for longer campaigns. In the mixed pools it lies on average 0.5 points below $U$ for the access classes in 2017 and less than 0.1 in 2018. Single toolboxes can differ by more, so Table~\ref{t:camp} lists $U$ as well. The test flows of a class are divided into ten consecutive blocks, and we draw ten toolboxes of $B=10$ flows from each block. Intervals are 95\% intervals from a two-level bootstrap over training seeds and time blocks. They do not cover variation between networks, and an interval of zero width only means that the event did not occur in our data.

\section{Results}
\subsection{Chance: redrawing multiplies it}
\begin{figure*}[t]\centering\includegraphics[width=\textwidth]{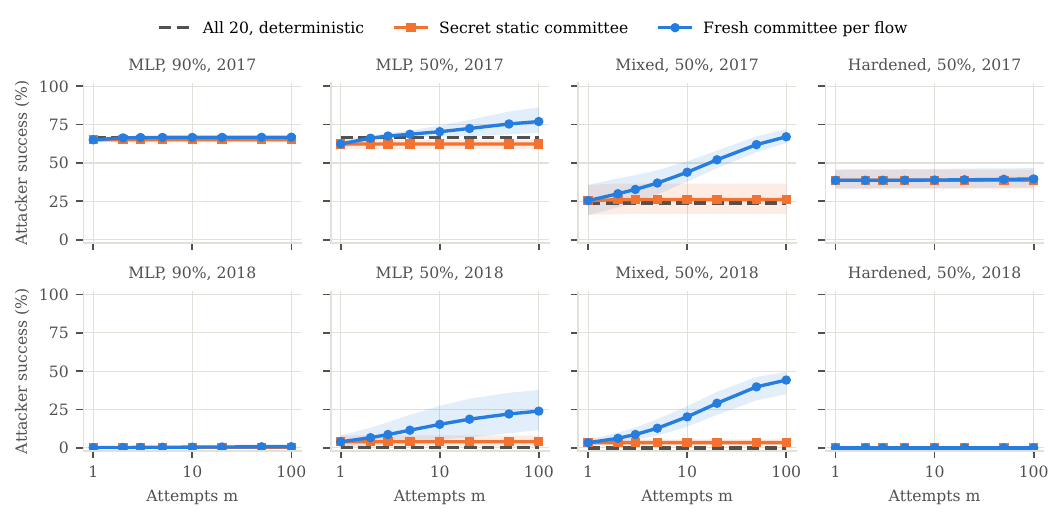}
\caption{Probability that at least one attempt stays undetected, for a pool-aware attacker with ten flows, access classes. Bands are 95\% bootstrap intervals. The full pool uses twice the model evaluations of a committee.}\label{f:attempts}\end{figure*}
\begin{table*}[t]\centering\caption{Probability (\%) that at least one attempt stays undetected, for a pool-aware attacker with ten flows, averaged over access classes, at 0.1\% calibrated FPR. ``Clean'' is the share of unmodified single flows missed by the full pool. ``One draw'' applies to static and fresh committees alike. Brackets are 95\% bootstrap intervals. ``Seeds'' is the range of the difference over training seeds.}\label{t:main}\footnotesize\setlength{\tabcolsep}{3.5pt}\resizebox{\textwidth}{!}{\begin{tabular}{llrrrrrrrr}\toprule
Data & Pool & Clean & All 20 & One draw & Static, 10 & Fresh, 10 & Fresh, 100 & Fresh$-$static, 10 & Seeds\\\midrule
2017 & MLP, 90\% & 31.3 & 66.7 {\scriptsize[66.7, 66.7]} & 65.1 {\scriptsize[63.5, 66.3]} & 65.1 {\scriptsize[63.5, 66.3]} & 66.7 {\scriptsize[66.7, 66.7]} & 66.8 {\scriptsize[66.7, 67.3]} & 1.6 {\scriptsize[0.4, 3.2]} & 0 to 6\\
2017 & MLP, 50\% & 34.1 & 66.7 {\scriptsize[66.7, 66.7]} & 62.4 {\scriptsize[59.2, 65.3]} & 62.4 {\scriptsize[59.3, 65.3]} & 70.4 {\scriptsize[67.1, 74.3]} & 77.0 {\scriptsize[69.8, 86.2]} & 8.0 {\scriptsize[5.3, 10.8]} & 1 to 15\\
2017 & Mixed, 50\% & 0.9 & 24.0 {\scriptsize[13.3, 35.6]} & 25.5 {\scriptsize[16.1, 35.7]} & 26.1 {\scriptsize[16.8, 36.6]} & 44.0 {\scriptsize[37.9, 51.1]} & 67.1 {\scriptsize[63.0, 72.1]} & 17.8 {\scriptsize[12.3, 23.6]} & 13 to 25\\
2017 & Hardened, 50\% & 34.1 & 38.7 {\scriptsize[33.3, 45.7]} & 38.7 {\scriptsize[33.3, 45.7]} & 38.7 {\scriptsize[33.3, 45.7]} & 38.9 {\scriptsize[33.5, 46.1]} & 39.6 {\scriptsize[34.0, 46.7]} & 0.2 {\scriptsize[0.0, 0.6]} & 0 to 1\\
\midrule
2018 & MLP, 90\% & 0.0 & 0.1 {\scriptsize[0.0, 0.6]} & 0.2 {\scriptsize[0.0, 0.6]} & 0.2 {\scriptsize[0.0, 0.6]} & 0.5 {\scriptsize[0.0, 1.7]} & 0.7 {\scriptsize[0.0, 2.5]} & 0.3 {\scriptsize[0.0, 1.1]} & 0 to 1\\
2018 & MLP, 50\% & 0.0 & 0.4 {\scriptsize[0.0, 1.5]} & 4.0 {\scriptsize[0.9, 8.0]} & 4.0 {\scriptsize[0.9, 8.1]} & 15.3 {\scriptsize[5.3, 27.4]} & 24.0 {\scriptsize[11.7, 37.7]} & 11.3 {\scriptsize[4.1, 19.7]} & 1 to 32\\
2018 & Mixed, 50\% & 0.0 & 0.0 {\scriptsize[0.0, 0.0]} & 3.4 {\scriptsize[1.9, 5.5]} & 3.4 {\scriptsize[1.9, 5.6]} & 20.2 {\scriptsize[13.8, 27.2]} & 44.2 {\scriptsize[35.0, 49.5]} & 16.8 {\scriptsize[11.9, 22.2]} & 0 to 33\\
2018 & Hardened, 50\% & 0.0 & 0.0 {\scriptsize[0.0, 0.0]} & 0.0 {\scriptsize[0.0, 0.0]} & 0.0 {\scriptsize[0.0, 0.0]} & 0.0 {\scriptsize[0.0, 0.0]} & 0.0 {\scriptsize[0.0, 0.0]} & 0.0 {\scriptsize[0.0, 0.0]} & 0 to 0\\
\bottomrule\end{tabular}
}\end{table*}
Figure~\ref{f:attempts} and Table~\ref{t:main} show the chance of a first success. In the mixed pool of 2018, no toolbox evades the vote of all members. One committee draw is evaded in \N{p18/het50/access one}\% of cases. Ten attempts raise this to \N{p18/het50/access fresh10}\% with fresh draws and 100 attempts to \N{p18/het50/access fresh100}\%, while a static committee stays at \N{p18/het50/access static100}\%. In 2017 the values are \N{p17/het50/access full}\% for all members, \N{p17/het50/access static10}\% for static and \N{p17/het50/access fresh10}\% for fresh draws at ten attempts. The difference between fresh and static draws has an interval above zero in both.

The effect depends on the pool. It needs flows that some committees miss and others catch. In 2018 the hardened pool and the 90\% MLP pool detect nearly all access flows under every action, and little is lost by redrawing. The 2018 mixed pool also detects everything when all members vote, but \N{p18/het50/access fresh100}\% of attackers get one flow past it within 100 fresh draws. A pool that looks perfect as a whole can contain many weak committees.

Table~\ref{t:class} gives the classes. The 2018 effect among access classes comes from the botnet alone, with \N{p18/het50/class Botnet Ares static10}\% for static and \N{p18/het50/class Botnet Ares fresh10}\% for fresh draws, while SSH guessing is always detected. This botnet sends only a few kinds of flows, so the 2018 figure describes few distinct events, whatever its interval. In 2017 the effect appears in the botnet (\N{p17/het50/class Botnet static10}\% against \N{p17/het50/class Botnet fresh10}\%), in SSH guessing (\N{p17/het50/class SSH-Patator static10}\% against \N{p17/het50/class SSH-Patator fresh10}\%) and at a low level in FTP guessing. For SSH, \N{p17/het50/class SSH-Patator clean10}\% of toolboxes contain a flow that the full pool misses without any modification. These come from two of the ten time blocks. They are failures of detection and are not caused by the attack or by the draw.

Theorem~\ref{t:floor} describes the flows that the full pool misses. In the \FloorPools{} pools with $k=10$ that miss any, between \FloorMin{} and \FloorMax{} distinct test flows evade the full pool in some training run. In at least \FloorLow\% of these cases per pool every evading action satisfies $q(a)\ge k/N$ even with separate thresholds, and the smallest value is \FloorWorst{} times that bound. The guaranteed factor $\pi$ is lower, with averages between \PiLow\% and \PiHigh\% over the pools. The large cost of fresh draws in the 2018 mixed pool lies outside the theorem, since the full pool misses nothing there. It consists of failures that randomization adds.

\subsection{Volume: redrawing leaves the average almost unchanged}\label{s:campaign}
\begin{table*}[t]\centering\caption{Campaigns against the mixed pool (\%). ``Clean'' is the share of toolboxes with a flow that the full pool misses unmodified. $U$ is a static committee known to the attacker. ``$-$ static'' is the 95\% interval of the paired difference between fresh draws and a secret static committee, where negative values favor fresh draws. The full vote does not depend on $n$ or $r$.}\label{t:camp}\footnotesize\setlength{\tabcolsep}{3pt}\resizebox{\textwidth}{!}{\begin{tabular}{llrrrrrrrrrrrr}\toprule
 & & & & & & \multicolumn{2}{c}{$n=1$, $r=10$} & \multicolumn{2}{c}{$n=20$, $r=20$} & \multicolumn{2}{c}{$n=1000$, $r=200$} & \multicolumn{2}{c}{$n=1000$, $r=1000$}\\
Data & Class & Clean & All 20 & One draw & $U$ & Fresh & $-$ static & Fresh & $-$ static & Fresh & $-$ static & Fresh & $-$ static\\\midrule
2017 & Access average & 5.3 & 24.0 & 25.5 & 26.7 & 45.0 & {\scriptsize[13.1, 25.0]} & 24.2 & {\scriptsize[-4.2, 0.1]} & 19.4 & {\scriptsize[-9.0, -4.3]} & 24.3 & {\scriptsize[-4.3, 0.2]}\\
2017 & Botnet & 0.0 & 55.9 & 56.8 & 60.0 & 89.0 & {\scriptsize[15.1, 44.8]} & 56.7 & {\scriptsize[-8.9, 3.8]} & 42.2 & {\scriptsize[-23.7, -10.1]} & 56.8 & {\scriptsize[-8.9, 4.1]}\\
2017 & FTP-Patator & 0.0 & 0.0 & 0.5 & 0.5 & 3.6 & {\scriptsize[0.3, 8.7]} & 0.0 & {\scriptsize[-1.6, 0.0]} & 0.0 & {\scriptsize[-1.6, 0.0]} & 0.0 & {\scriptsize[-1.6, 0.0]}\\
2017 & SSH-Patator & 16.0 & 16.0 & 19.1 & 19.5 & 42.6 & {\scriptsize[15.5, 32.1]} & 16.0 & {\scriptsize[-4.7, -2.1]} & 16.0 & {\scriptsize[-4.7, -2.1]} & 16.0 & {\scriptsize[-4.7, -2.1]}\\
\midrule
2018 & Access average & 0.0 & 0.0 & 3.4 & 3.4 & 21.4 & {\scriptsize[12.8, 23.5]} & 0.2 & {\scriptsize[-5.0, -1.8]} & 0.0 & {\scriptsize[-5.6, -1.9]} & 0.0 & {\scriptsize[-5.6, -1.9]}\\
2018 & Botnet Ares & 0.0 & 0.0 & 6.8 & 6.9 & 42.7 & {\scriptsize[25.3, 46.9]} & 0.4 & {\scriptsize[-10.1, -3.4]} & 0.0 & {\scriptsize[-10.8, -3.5]} & 0.0 & {\scriptsize[-10.8, -3.5]}\\
2018 & SSH-BruteForce & 0.0 & 0.0 & 0.0 & 0.0 & 0.0 & {\scriptsize[0.0, 0.0]} & 0.0 & {\scriptsize[0.0, 0.0]} & 0.0 & {\scriptsize[0.0, 0.0]} & 0.0 & {\scriptsize[0.0, 0.0]}\\
\bottomrule\end{tabular}
}\end{table*}
\begin{figure*}[t]\centering\includegraphics[width=\textwidth]{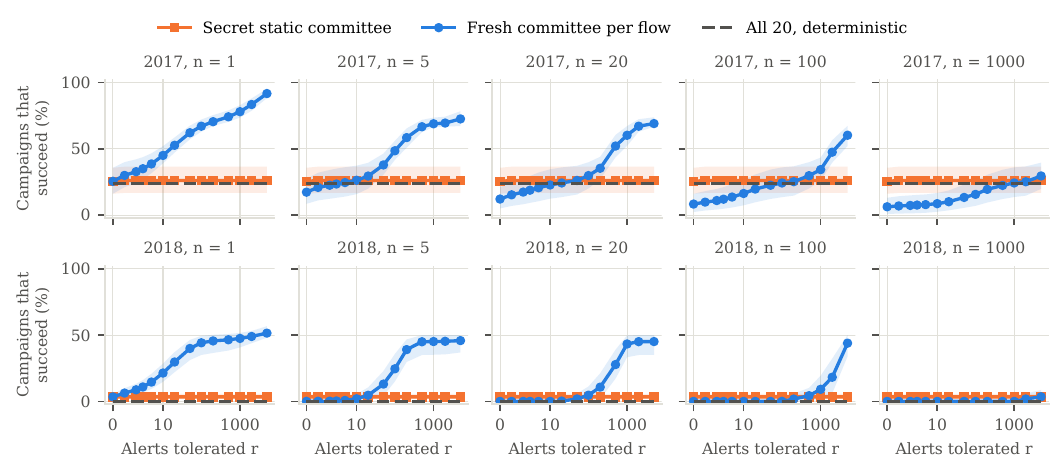}
\caption{Mixed pool, access classes: probability that a campaign gets $n$ flows through before alert $r+1$.}\label{f:campaign}\end{figure*}
The value of knowing the committee, $U-q^\star$, is small in the main setting. It averages \N{p17/het50/access secrecy} points in the 2017 mixed pool and \N{p18/het50/access secrecy} in 2018, and reaches at most \X{p17/het50/access secrecy} points in any training run of these. By Proposition~\ref{p:share} the expected share of passing flows is then almost the same for both policies. Over 100 attempts it is \N{p17/het50/access share}\% for a static committee and \N{p17/het50/access one}\% for fresh draws in 2017, and \N{p18/het50/access share}\% and \N{p18/het50/access one}\% in 2018.

The policies differ in how this volume is distributed. Figure~\ref{f:campaign} shows campaigns that need $n$ flows, and Table~\ref{t:camp} gives the access classes with intervals. At $n=1$ and $r=10$ fresh draws are worse than a static committee wherever committees disagree. At $n=1{,}000$ and $r=200$ they are better in both years, by \N{p17/het50/access camp n1000 r200 static-fresh} points \I{p17/het50/access camp n1000 r200 static-fresh} in 2017 and \N{p18/het50/access camp n1000 r200 static-fresh} \I{p18/het50/access camp n1000 r200 static-fresh} in 2018. With more tolerated alerts the 2017 advantage shrinks, and at $r=1{,}000$ its interval includes zero. We tested many combinations of $n$ and $r$ and chose no primary one in advance, so single cells should be read with care.

This advantage is relative to a random static committee. The vote of all 20 members is deterministic, so its value does not depend on $n$ or $r$. In 2018 it is never evaded, and fresh draws cannot improve on it. For password guessing in 2017, fresh draws at $n=1{,}000$ and $r=200$ reach the value of the full vote, \N{p17/het50/class SSH-Patator camp n1000 r200 fresh}\% for SSH and \N{p17/het50/class FTP-Patator camp n1000 r200 fresh}\% for FTP, and do not go below it. Only for the 2017 botnet are fresh draws better than the full vote, with \N{p17/het50/class Botnet camp n1000 r200 fresh}\% against \N{p17/het50/class Botnet full}\%, and a botnet that needs 1{,}000 undetected flows is not the typical case. We conclude that the volume argument for redrawing is correct in theory and gave no benefit for guessing traffic in these data beyond what the full vote provides.

Keying the draw to the source address does not combine the strengths of the policies. In 2018, 100 probes find a failing committee with probability \N{p18/het50/access keyed1}\% from one address, \N{p18/het50/access keyed10}\% from ten and \N{p18/het50/access keyed100}\% from 100. After that, everything sent from the same address passes. A campaign with $n=1{,}000$ and $r=99$ thus succeeds in \N{p18/het50/access keyed100}\% of cases with 100 addresses, compared with \N{p18/het50/access static100}\% for one static committee and \N{p18/het50/access camp n1000 r99 fresh}\% for fresh draws. The botnets in the data use five (2017) and ten (2018) sources.

\subsection{What the attacker needs to know}
The surrogate attacker ranks actions with its own pool. With a single flow against the 2017 mixed pool, it succeeds in \N{p17/het50/access sur one}\% of cases at the first attempt. Repeating the same action ten times against fresh draws gives \N{p17/het50/access sur fresh10}\%, and its ten best actions against a static committee \N{p17/het50/access sur static10}\%. In 2018 the values are \N{p18/het50/access sur one}\%, \N{p18/het50/access sur fresh10}\% and \N{p18/het50/access sur static10}\%. The pool-aware attacker reaches \N{p17/het50/access B1 fresh10}\% and \N{p18/het50/access B1 fresh10}\% against ten fresh draws. Access to the pool is not needed to profit from retries.

\subsection{Committee size, thresholds and actions}\label{s:robust}
\begin{figure}[t]\centering\includegraphics[width=\columnwidth]{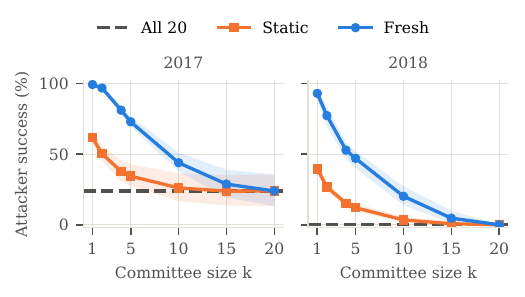}
\caption{Mixed pools with committees of size $k$: success within ten attempts.}\label{f:sweeps}\end{figure}
\begin{table}[t]\centering\caption{Variants of the comparison in Table~\ref{t:main} (\%), ten attempts. ``Gap'' is fresh minus static.}\label{t:abl}\scriptsize\setlength{\tabcolsep}{2.6pt}\resizebox{\columnwidth}{!}{\begin{tabular}{lllrrrrr}\toprule
Data & Pool & Variant & All 20 & One & Static & Fresh & Gap\\\midrule
2017 & MLP, 50\% & Main setting & 66.7 & 62.4 & 62.4 & 70.4 & 8.0 {\scriptsize[5.3, 10.8]}\\
2017 & MLP, 50\% & Padding only & 38.7 & 38.7 & 38.7 & 38.8 & 0.2 {\scriptsize[0.0, 0.5]}\\
2017 & MLP, 50\% & Two segments & 61.1 & 59.0 & 59.0 & 66.6 & 7.6 {\scriptsize[4.1, 11.6]}\\
2017 & MLP, 50\% & Margin 0.1 & 61.5 & 59.2 & 59.3 & 68.6 & 9.4 {\scriptsize[6.6, 12.4]}\\
2017 & MLP, 50\% & Margin 0.5 & 43.3 & 45.0 & 45.0 & 58.9 & 13.9 {\scriptsize[10.3, 17.6]}\\
2017 & MLP, 50\% & All 320 actions & 66.7 & 64.1 & 64.2 & 76.5 & 12.4 {\scriptsize[7.8, 16.9]}\\
2017 & MLP, 50\% & Shared threshold & 65.1 & 62.1 & 62.1 & 70.1 & 8.0 {\scriptsize[5.4, 10.8]}\\
2017 & MLP, 50\% & FPR 1\% & 36.0 & 36.2 & 36.2 & 37.6 & 1.5 {\scriptsize[0.2, 3.5]}\\
\midrule
2017 & Mixed, 50\% & Main setting & 24.0 & 25.5 & 26.1 & 44.0 & 17.8 {\scriptsize[12.3, 23.6]}\\
2017 & Mixed, 50\% & Padding only & 17.7 & 19.1 & 19.4 & 31.6 & 12.3 {\scriptsize[9.3, 15.3]}\\
2017 & Mixed, 50\% & Two segments & 22.0 & 23.7 & 24.2 & 41.5 & 17.2 {\scriptsize[11.9, 22.6]}\\
2017 & Mixed, 50\% & Margin 0.1 & 23.1 & 24.4 & 25.1 & 42.0 & 16.9 {\scriptsize[11.8, 22.3]}\\
2017 & Mixed, 50\% & Margin 0.5 & 19.0 & 19.6 & 20.7 & 34.3 & 13.6 {\scriptsize[10.7, 16.8]}\\
2017 & Mixed, 50\% & All 320 actions & 38.3 & 40.2 & 40.7 & 58.2 & 17.5 {\scriptsize[12.7, 22.3]}\\
2017 & Mixed, 50\% & Shared threshold & 37.1 & 42.4 & 42.9 & 59.7 & 16.8 {\scriptsize[12.2, 21.3]}\\
2017 & Mixed, 50\% & FPR 1\% & 3.7 & 5.6 & 5.9 & 16.2 & 10.3 {\scriptsize[5.8, 15.5]}\\
\midrule
2018 & MLP, 50\% & Main setting & 0.4 & 4.0 & 4.0 & 15.3 & 11.3 {\scriptsize[4.1, 19.7]}\\
2018 & MLP, 50\% & Padding only & 0.0 & 0.0 & 0.0 & 0.0 & 0.0 {\scriptsize[0.0, 0.0]}\\
2018 & MLP, 50\% & Two segments & 0.3 & 0.6 & 0.6 & 1.6 & 1.0 {\scriptsize[0.0, 2.2]}\\
2018 & MLP, 50\% & Margin 0.1 & 0.4 & 1.8 & 1.8 & 9.2 & 7.4 {\scriptsize[2.1, 14.7]}\\
2018 & MLP, 50\% & Margin 0.5 & 0.0 & 0.0 & 0.0 & 0.1 & 0.1 {\scriptsize[0.0, 0.4]}\\
2018 & MLP, 50\% & All 320 actions & 75.2 & 76.5 & 77.3 & 95.0 & 17.6 {\scriptsize[11.2, 24.3]}\\
2018 & MLP, 50\% & Shared threshold & 1.1 & 3.9 & 4.0 & 13.9 & 9.9 {\scriptsize[3.4, 17.7]}\\
2018 & MLP, 50\% & FPR 1\% & 0.0 & 0.0 & 0.0 & 0.0 & 0.0 {\scriptsize[0.0, 0.0]}\\
\midrule
2018 & Mixed, 50\% & Main setting & 0.0 & 3.4 & 3.4 & 20.2 & 16.8 {\scriptsize[11.9, 22.2]}\\
2018 & Mixed, 50\% & Padding only & 0.0 & 0.0 & 0.0 & 0.1 & 0.1 {\scriptsize[0.0, 0.2]}\\
2018 & Mixed, 50\% & Two segments & 0.0 & 1.6 & 1.7 & 10.8 & 9.1 {\scriptsize[4.4, 14.9]}\\
2018 & Mixed, 50\% & Margin 0.1 & 0.0 & 3.1 & 3.1 & 18.7 & 15.6 {\scriptsize[10.5, 21.2]}\\
2018 & Mixed, 50\% & Margin 0.5 & 0.0 & 2.0 & 2.0 & 12.7 & 10.7 {\scriptsize[5.1, 17.0]}\\
2018 & Mixed, 50\% & All 320 actions & 0.0 & 9.7 & 9.8 & 39.6 & 29.8 {\scriptsize[24.7, 34.5]}\\
2018 & Mixed, 50\% & Shared threshold & 0.0 & 9.2 & 9.3 & 31.4 & 22.1 {\scriptsize[17.2, 26.4]}\\
2018 & Mixed, 50\% & FPR 1\% & 0.0 & 0.0 & 0.0 & 0.1 & 0.1 {\scriptsize[0.0, 0.1]}\\
\bottomrule\end{tabular}
}\end{table}
Figure~\ref{f:sweeps} varies the committee size in the mixed pools. In 2018, ten fresh attempts succeed in \N{p18/het50/a0.001_k4_cal/access fresh10}\% of cases at $k=4$, \N{p18/het50/access fresh10}\% at $k=10$ and \N{p18/het50/a0.001_k15_cal/access fresh10}\% at $k=15$. A static committee also gains from size. The value of secrecy $U-q^\star$ grows for small committees, to an average of \N{p17/het50/a0.001_k4_cal/access secrecy} points at $k=4$ in 2017, with a maximum of \X{p17/het50/a0.001_k4_cal/access secrecy} over training runs, and to \N{p18/het50/a0.001_k1_cal/access secrecy} at $k=1$ in 2018 with a maximum of \X{p18/het50/a0.001_k1_cal/access secrecy}.

Table~\ref{t:abl} varies the actions and the calibration. With padding alone the 2017 gap in the mixed pool is \N{p17/het50/a0.001_k10_cal-padonly/access gap10} points, and in 2018 hardly any policy is evaded. The 2018 effect therefore needs splitting. With at most two segments, where the feature model is most accurate, the gaps are \N{p17/het50/a0.001_k10_cal-two/access gap10} \I{p17/het50/a0.001_k10_cal-two/access gap10} and \N{p18/het50/a0.001_k10_cal-two/access gap10} \I{p18/het50/a0.001_k10_cal-two/access gap10} points. We also require evasions to clear every threshold by a margin of 0.1 or 0.5 benign standard deviations, as a guard against errors of the feature model that favor the attacker. The gaps at the larger margin are \N{p17/het50/a0.001_k10_cal-margin0.5/access gap10} and \N{p18/het50/a0.001_k10_cal-margin0.5/access gap10} points. The extended action set raises evasion of the mixed pools, and the 2018 gap grows to \N{p18/het50/a0.001_k10_cal-all/access gap10} points. A threshold shared by all committees, without member scaling, raises evasion of the mixed pools, because some committees become far too lenient. At 1\% FPR the 2017 gap in the mixed pool falls to \N{p17/het50/a0.01_k10_cal/access gap10} points and the 2018 gap to \N{p18/het50/a0.01_k10_cal/access gap10}. 

\section{Using known attacks}\label{s:audited}
\begin{table*}[t]\centering\caption{Evasion (\%) on the later half of the test flows with ten flows per attacker. The attacker knows the deployed models, weights and committees, except that fresh draws are random. M90 and M50 are the MLP pools. The three groups differ in which attacked flows the defender could use.}\label{t:audited}\footnotesize\setlength{\tabcolsep}{4.5pt}\begin{tabular}{lrrrrrrrrrrrr}\toprule
 & \multicolumn{4}{c}{Access, 2017} & \multicolumn{4}{c}{Access, 2018} & \multicolumn{2}{c}{Floods, 2017} & \multicolumn{2}{c}{Floods, 2018}\\
Defense & M90 & M50 & Mix & Hard & M90 & M50 & Mix & Hard & Mix & Hard & Mix & Hard\\\midrule
\multicolumn{13}{l}{\emph{No attack data}}\\
All 20, equal weights & 66.7 & 66.7 & 26.5 & 44.8 & 0.4 & 1.6 & 0.0 & 0.0 & 18.8 & 40.2 & 0.0 & 20.6\\
Static committee, random & 65.5 & 63.5 & 30.0 & 44.8 & 0.7 & 5.6 & 4.3 & 0.0 & 22.5 & 40.9 & 2.7 & 20.6\\
Fresh committee, 10 attempts & 66.7 & 70.5 & 48.0 & 45.3 & 2.0 & 17.5 & 22.2 & 0.0 & 34.4 & 44.5 & 11.7 & 27.5\\
Eight tree models only & -- & -- & 19.1 & -- & -- & -- & 0.0 & -- & 13.9 & -- & 0.0 & --\\
Eight networks only & -- & -- & 66.4 & -- & -- & -- & 6.1 & -- & 50.9 & -- & 45.8 & --\\
\midrule
\multicolumn{13}{l}{\emph{Audit data from all attack families}}\\
Audited committee & 47.0 & 45.7 & 15.8 & 44.7 & 0.0 & 0.4 & 1.1 & 0.0 & 12.9 & 39.2 & 1.9 & 18.3\\
All 20, audited weights & 61.3 & 53.4 & 14.1 & 45.2 & 0.0 & 0.0 & 0.0 & 0.0 & 12.5 & 41.1 & 0.9 & 14.0\\
Fresh from best 1\%, 10 attempts & 57.2 & 51.5 & 20.2 & 44.8 & 0.0 & 1.2 & 4.5 & 0.0 & 21.0 & 41.2 & 7.1 & 23.5\\
\midrule
\multicolumn{13}{l}{\emph{Measured family absent from the audit}}\\
Audited committee & 60.9 & 59.6 & 25.7 & 44.7 & 0.0 & 0.4 & 3.9 & 0.0 & 13.6 & 40.9 & 2.2 & 20.6\\
All 20, audited weights & 63.4 & 59.9 & 21.2 & 45.2 & 0.0 & 0.0 & 0.0 & 0.0 & 15.0 & 42.8 & 0.9 & 22.4\\
Fresh from best 1\%, 10 attempts & 66.7 & 67.6 & 31.4 & 44.8 & 0.0 & 1.2 & 20.0 & 0.0 & 22.2 & 44.4 & 9.0 & 27.5\\
\bottomrule\end{tabular}
\end{table*}
\begin{table*}[t]\centering\caption{Mixed pool by class (\%), ten flows per attacker. ``Weighted'' is the full pool with audited weights. ``Held out'' removes the attack family of the row from the audit. $\dagger$ marks floods.}\label{t:class}\footnotesize\setlength{\tabcolsep}{3.5pt}\resizebox{\textwidth}{!}{\begin{tabular}{llrrrrrrrrrrr}\toprule
 & & & \multicolumn{4}{c}{All test flows, ten attempts} & \multicolumn{6}{c}{Later half, attacker knows the defense}\\
Data & Class & Clean & All 20 & One & Static & Fresh & All 20 & Random & Audited & held out & Weighted & held out\\\midrule
2017 & Botnet & 0.0 & 55.9 & 56.8 & 58.7 & 87.8 & 44.6 & 51.6 & 12.9 & 42.7 & 8.2 & 29.5\\
2017 & FTP-Patator & 0.0 & 0.0 & 0.5 & 0.5 & 3.4 & 0.0 & 1.1 & 0.0 & 0.0 & 0.0 & 0.0\\
2017 & SSH-Patator & 2.6 & 16.0 & 19.1 & 19.3 & 40.7 & 34.8 & 37.4 & 34.4 & 34.4 & 34.2 & 34.2\\
2017 & DDoS$^\dagger$ & 0.0 & 0.0 & 0.7 & 0.7 & 3.7 & 0.0 & 0.1 & 0.0 & 0.0 & 0.0 & 0.0\\
2017 & DoS GoldenEye$^\dagger$ & 0.0 & 0.6 & 1.4 & 1.5 & 6.9 & 0.0 & 0.6 & 0.0 & 0.0 & 0.0 & 0.0\\
2017 & DoS Hulk$^\dagger$ & 0.0 & 0.0 & 0.0 & 0.0 & 0.2 & 0.0 & 0.0 & 0.0 & 0.0 & 0.0 & 0.0\\
2017 & DoS Slowhttptest$^\dagger$ & 3.6 & 19.9 & 28.5 & 29.5 & 52.3 & 31.4 & 49.9 & 24.5 & 28.6 & 23.4 & 38.9\\
2017 & DoS Slowloris$^\dagger$ & 0.8 & 33.3 & 38.0 & 38.7 & 74.7 & 62.4 & 61.7 & 40.0 & 39.6 & 39.1 & 35.9\\
\midrule
2018 & Botnet Ares & 0.0 & 0.0 & 6.8 & 6.8 & 40.4 & 0.0 & 8.5 & 2.1 & 7.7 & 0.0 & 0.0\\
2018 & SSH-BruteForce & 0.0 & 0.0 & 0.0 & 0.0 & 0.0 & 0.0 & 0.0 & 0.0 & 0.0 & 0.0 & 0.0\\
2018 & DDoS-HOIC$^\dagger$ & 0.0 & 0.0 & 1.4 & 1.5 & 11.8 & 0.0 & 2.3 & 0.7 & 1.5 & 0.7 & 0.7\\
2018 & DDoS-LOIC-UDP$^\dagger$ & 0.0 & 0.0 & 2.7 & 2.7 & 8.8 & 0.0 & 5.5 & 5.0 & 5.1 & 1.9 & 2.0\\
2018 & DoS Hulk$^\dagger$ & 0.0 & 0.0 & 0.3 & 0.3 & 2.9 & 0.0 & 0.3 & 0.0 & 0.1 & 0.0 & 0.0\\
\bottomrule\end{tabular}
}\end{table*}
Committees differ. In the 2017 mixed pool the median committee is evaded on \N{p17/het50/luck p50}\% of single access flows by an attacker who knows it, but one in twenty is evaded on \N{p17/het50/luck p95}\% or more. About \N{p17/het50/bad}\% of committees are at least ten points worse than the full pool. A defender can examine its committees before deployment by running known attacks against them. We call this an audit. The same attacked flows could also serve the other designs, so we compare three uses.
\begin{itemize}
\item \emph{Audited committee.} Attack every committee, average its evasion over classes, and deploy one with the lowest average. If committees tie, we report the average over all of them. The attacker is told the choice.
\item \emph{Audited weights.} Keep all 20 members and fit nonnegative weights that separate the attacked flows from benign calibration flows. Recalibrate the threshold.
\item \emph{Fresh draws from the best 1\%.} Redraw per flow among the 1{,}847 committees with the lowest average.
\end{itemize}
The audit uses the earlier half of the test flows of each class and all main actions. Results are for the later half. We repeat each audit with the whole attack family of the measured class removed, where the families are password guessing, botnets and floods.

\textbf{Without attack data, plain designs do best in the mixed pools.} A random committee is evaded more often than the full vote, by \N{audit/p17/het50/access random - full} points \I{audit/p17/het50/access random - full} in 2017 and \N{audit/p18/het50/access random - full} \I{audit/p18/het50/access random - full} in 2018, and fresh draws are worst. In the MLP pools of 2017 the order of the first two is reversed (Table~\ref{t:main}). The composition of the pool matters more than the policy. In 2017 the eight tree models alone, at 40\% of the full cost, are evaded in \N{audit/p17/het50/access trees}\% of access cases against \N{audit/p17/het50/access full}\% for all 20, a difference of \N{audit/p17/het50/access full - trees} points \I{audit/p17/het50/access full - trees}. Their FPR on test traffic is \N{audit/p17/het50/_fpr trees}\%, close to the \N{p17/het50/fpr_full}\% of the full pool. In 2018 neither is evaded. The eight networks alone are evaded in \N{audit/p17/het50/access networks}\% and \N{audit/p18/het50/access networks}\%. Averaging lets weak members dilute strong ones, and a random committee can draw mostly weak ones. We compared member types only after seeing these data, so the advantage of the trees needs confirmation elsewhere.

\textbf{Known attacks help in 2017, mostly against the botnet.} The audited mixed committee is evaded in \N{audit/p17/het50/access audited}\% of access cases and the weighted pool in \N{audit/p17/het50/access stacked}\%. The gain of the committee over the full pool is \N{audit/p17/het50/access full - audited} points \I{audit/p17/het50/access full - audited}. Its difference to the weighted pool is \N{audit/p17/het50/access audited - stacked} points \I{audit/p17/het50/access audited - stacked}, so the gain comes from the attack data and not from using a committee. Compared with the trees, which use no attack data, it is \N{audit/p17/het50/access trees - audited} points \I{audit/p17/het50/access trees - audited}. For the botnet, evasion falls from \N{audit/p17/het50/class Botnet full}\% with the full vote to \N{audit/p17/het50/class Botnet audited}\%, and for SSH guessing from \N{audit/p17/het50/class SSH-Patator full}\% to \N{audit/p17/het50/class SSH-Patator audited}\%. In 2018 the audit is of no use. Most committees detect every audit flow, so the audit cannot separate them, and the average tied committee is evaded in \N{audit/p18/het50/access audited}\% of cases while the full vote never is.

Fresh draws from the best 1\% give \N{audit/p17/het50/access top fresh10}\% and \N{audit/p18/het50/access top fresh10}\% after ten attempts, far below unrestricted fresh draws with \N{audit/p17/het50/access fresh10}\% and \N{audit/p18/het50/access fresh10}\%. A defender who redraws should restrict the draw in this way.

\begin{figure}[!b]
\centering
\includegraphics[width=\columnwidth]{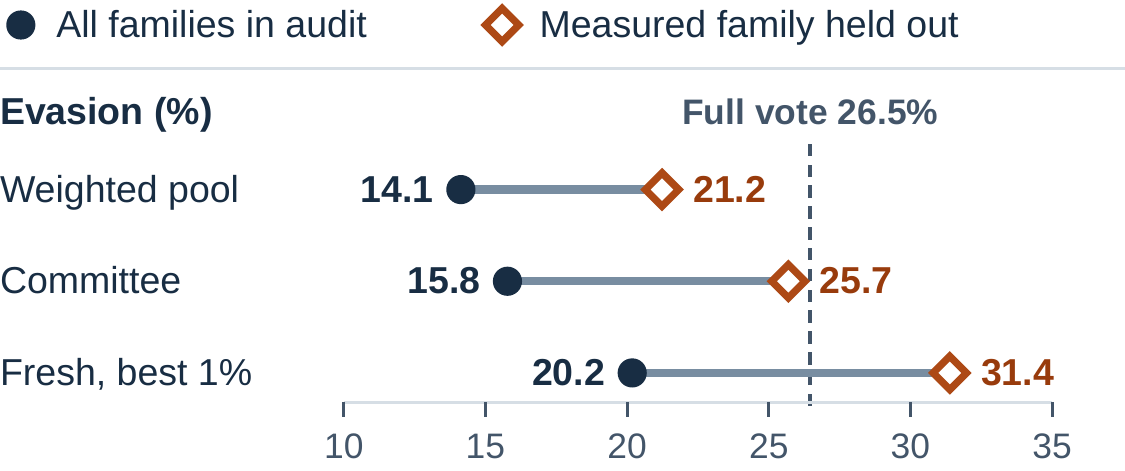}
\caption{Holding out the measured family raises evasion for all three defenses. Access averages for the 2017 mixed pool on the later half of the test flows (Table~\ref{t:audited}). Fresh draws use ten attempts.}
\label{f:families}
\end{figure}

\textbf{Unknown attack families gain little.} When the family is withheld (Figure~\ref{f:families}), the audited committee in the 2017 mixed pool is evaded in \N{audit/p17/het50/access audited held}\% of access cases, a difference of \N{audit/p17/het50/access full - audited held} points \I{audit/p17/het50/access full - audited held} to the full vote. In 2018 it is worse than the full vote and close to a random committee, since up to \N{audit/p18/het50/_ties held}\% of all committees tie. The weighted pool keeps a gain of \N{audit/p17/het50/access full - stacked held} points \I{audit/p17/het50/access full - stacked held} in 2017. An audit protects mainly against the attacks it contains.

The flows are repetitive within a class, so even the results with known families show that a choice keeps its value over time, and no more than that. Table~\ref{t:audited} makes many comparisons, and we give no correction for their number.

\section{Case study: errors in a single-draw evaluation}\label{s:audit}
\begin{table}[t]\centering\caption{Rerunning the inherited attacks (\%, 20{,}000 malicious flows). ``Clean miss'' is the share of reported successes already missed without any attack. ``Replays'' is the exact chance that a reported success passes again. ``No check'' is evasion of the same outputs without the faulty validity check.}\label{t:audit}\scriptsize\setlength{\tabcolsep}{3pt}\resizebox{\columnwidth}{!}{\begin{tabular}{lrrrrrrr}\toprule
 & \multicolumn{4}{c}{Random committee} & \multicolumn{3}{c}{Single MLP}\\
Attack & Reported & Clean miss & Replays & No check & Reported & Clean miss & No check\\\midrule
Salt and pepper & 6.6 & 57.4 & 75.2 & 5.5 & 6.3 & 24.3 & 6.4\\
HopSkipJump & 1.3 & 80.5 & 84.9 & 6.2 & 1.2 & 63.5 & 7.1\\
Blended noise & 2.5 & 53.6 & 80.4 & 6.7 & 3.3 & 26.8 & 9.3\\
\bottomrule\end{tabular}
}\end{table}
Our study began with an unpublished detector that uses the 90\% design with fresh committees and a report that it lowers attack success relative to a single network. We reran its attack code and checkpoints without changes and then computed exact miss probabilities for the flows it produced. The rerun matches the recorded results closely, for example 1.3\% against a recorded 1.4\% for HopSkipJump. Three problems explain most of what was reported.

First, the denominator includes flows that the detector already misses. For HopSkipJump on the random committee, 80.5\% of the successes needed no attack (Table~\ref{t:audit}). Second, the code enforces $\min\le\mathrm{mean}\le\max$ on features that were each scaled to $[0,1]$ separately. That order need not survive separate scaling, and 55.7\% of \emph{unmodified} malicious flows fail the check and can never count as successes. Removing it multiplies HopSkipJump's evasion by more than four for both detectors. Third, success is recorded from one draw of the committee, and the attack keeps whichever candidate got a lucky draw. For salt-and-pepper noise a recorded success passes again with probability 75.2\%.

None of these errors is particular to this code. We suggest that evaluations of randomized detectors report the clean miss rate, run constraint checks on unmodified inputs, state how often the committee is redrawn, and give $q$ and evasion after $m$ attempts in place of the outcome of one draw.

\section{Related work}
\textbf{Randomized classifiers.} Pinot et al.~\cite{pinot} argued that randomization can improve worst-case robustness. Dbouk and Shanbhag showed that standard attacks overestimate the robustness of randomized ensembles~\cite{dbouk22} and characterized when randomization helps~\cite{dbouk23}. Gnecco Heredia et al.~\cite{gnecco} proved that for any probabilistic binary classifier some deterministic classifier has no larger adversarial risk. Our audits search for such a classifier among committees and weightings. Vorobeychik and Li~\cite{vorobeychik} studied optimal randomization against a strategic adversary. These results concern a single attempt. Lucas et al.~\cite{lucas} analyzed repeated attempts, compared randomized image defenses with versions that fix the random seed, and recommended deterministic analogs. They also note that both versions have the same expected accuracy on a single attempt. Our static committee is such a version. We extend the comparison to campaigns with alert budgets and to adaptive replay, and add what holds specifically for committees drawn from a pool.

\textbf{Moving-target defense.} Evans, Nguyen-Tuong and Knight~\cite{evans} compared static with repeated randomization for low-level software diversity. They showed that rerandomizing after every probe costs a brute-force attacker at most a factor of two, and that it helps most against incremental attacks that need several successes. Our setting differs in that a randomized detector fails on a share of all draws instead of one secret key. Redrawing can then harm the defender without bound, and successes are not lost when the draw changes.

\textbf{Randomization in intrusion detection.} Biggio et al.~\cite{biggio} proposed randomizing multiple-classifier systems to hide their decision function. Anagram~\cite{anagram} hides a random mask from mimicry attacks, and Pastrana et al.~\cite{pastrana} later recovered such masks by interacting with the detector. Combinatorial boosting~\cite{izmailov}, HybridMTD~\cite{hybridmtd}, MTD-AD~\cite{mtdad}, Morphence~\cite{morphence} and StratDef~\cite{stratdef} vary models over inputs or time, and Rashid and Such~\cite{rashid} evaded such defenses for malware detection. The time between redraws is a design parameter in all of them. HybridMTD draws four of ten models, which is outside Theorem~\ref{t:floor} because four does not divide ten. The propositions apply. Stateful defenses~\cite{chen} track queries instead.

\textbf{Attacks on traffic.} Realistic attacks act on packets and propagate to features~\cite{pierazzi,apruzzese,tantra}. We restrict the actions until propagation can be computed and checked, which gives up generality for an exhaustive search. The time split and the reporting of base rates follow Arp et al.~\cite{arp}.

\section{Limitations}
Both datasets come from testbeds of the same group and use one flow exporter. Each guessing class is one host attacking one server, and training and test flows share attack tools. The flows are repetitive, so results on later flows show stability over time and not generalization to new traffic. The 2017 detectors do not recognize SSH guessing from our own client. The replay covers failed SSH logins and HTTP. We could not replay the botnets, whose operators also control the server and could change both directions. That would make the attacker stronger than ours. The main action set is small, with at most three actions for an FTP flow and 15 for an SSH flow, and contains no dummy packets, uneven splits or changes by the server. A richer one could raise $U$ above $q^\star$ and shift volume in favor of fresh draws.

Flow classifiers are not the only defense. A rule that flags more than ten connections per minute from one source to one service catches every guessing flow in both datasets except one, and flags at most 0.75\% of benign flows to ports 21 and 22. It also flags nearly all flows of the 2018 botnet, though at the price of a third of all benign flows. Our numbers concern attackers that such rules do not stop, for example because they spread over time or addresses. The FPR in 2017 is above its nominal value, so evasion at a true 0.1\% would be higher. We assume that the attacker learns whether an attempt raised an alert. Alerts from one source are often merged in practice, in which case $r$ counts merged alerts. We have not measured throughput.

\section{Conclusion}
Against an attacker who can retry, redrawing a random committee for every flow raises the chance that something stays undetected and leaves the expected amount almost unchanged. It can beat a fixed random committee when a campaign needs many flows and alerts are acted on. In our data that advantage did not extend beyond the full vote of the pool for the attack that needs volume, password guessing. Evaluations with a single attempt show neither side of this trade.

A defender should first check whether the full vote, or a subset of strong members, already does better than any random committee. Known attacks can help to choose such a subset, mainly against attacks of the same kind. If draws must be repeated, they should come from committees that survived such a test, and they should not be tied to source addresses that an attacker can multiply.

These conclusions rest on two related testbeds with one or few sources per attack. A dataset with several independent guessing tools and botnets would be the most useful next test.

\end{document}